\documentclass[twocolumn]{aastex701}

\usepackage{amsmath,graphicx}
\usepackage{amsbsy, amssymb, amsfonts}
\usepackage{bm}
\usepackage{stmaryrd}
\usepackage{mathtools}
\usepackage{empheq}
\usepackage{multirow}
\usepackage{float} 
\usepackage[footnotesize]{caption}
\usepackage{colortbl}   
\usepackage{tabularx} 
\definecolor{Mygrey}{rgb}{0.7,0.7,0.7}
\definecolor{Mylightgrey}{rgb}{0.9,0.9,0.9}
\definecolor{Myverylightgrey}{rgb}{0.97,0.97,0.97}
\definecolor{Myyellowgreen}{rgb}{0.5,0.5,0.2}
\definecolor{Myverydarkgrey}{rgb}{0.4,0.4,0.4}
\definecolor{Myred}{rgb}{0.7,0,0}
\definecolor{Mygreen}{rgb}{0,0.5,0.5}
\definecolor{Mydarkblue}{rgb}{0,0,0.5}
\definecolor{Mypurple}{rgb}{0.5,0,0.5}
\definecolor{Myblue}{rgb}{0,0,0.7}
\newcommand{\ie}{\emph{i.e.}, }
\newcommand{\eg}{\emph{e.g.}, }
\newcommand{\bs}[1]{\boldsymbol{#1}} 
\newcommand{\bsmat}[1]{\mathbf{#1}}
\newcommand{\norm}[3][]{#1\lVert#2#1\rVert_{#3}} 
\newcommand{\upto}[1]{\llbracket #1 \rrbracket}
\newcommand{\im}{\mathrm{i}\mkern1mu} 
\newcommand{\conj}[1]{#1^{*}} 
\newcommand{\bc}[1]{\boldsymbol{\mathcal #1}}
\newcommand{\ud}{\mathrm{d}}
\newcommand{\iid}{%
  \ifmmode
  \mathrm{i.i.d.}%
  \else%
  i.i.d.\@\xspace%
  \fi%
}
\newcommand{\adj}[1]{#1^{\dagger}} 
\DeclareMathOperator{\diag}{diag}
\DeclareMathOperator{\rlog}{rlog}

\shorttitle{RAPHA}
\shortauthors{Chu et al.}

\begin{document}

\title{RAPHA --- RAndom PHased Arrays for data dimensionality reduction in radio astronomy: from compressed acquisition to image formation}

\author[orcid=0009-0004-1056-5619,gname=Chung San,sname=Chu]{Chung San Chu}
\affiliation{Institute of Sensors, Signals and Systems, Heriot-Watt University, Edinburgh EH14 4AS, UK}
\email{cc2040@hw.ac.uk}

\author[orcid=0000-0002-3708-9374,gname=Olivier,sname=Leblanc]{Olivier Leblanc}
\affiliation{ISPGroup, INMA/ICTEAM, UCLouvain, 1348 Louvain-la-Neuve, Belgium}
\email{oliviero3@hotmail.com}

\author[orcid=0009-0004-7302-5062,gname=David,sname=Leeb]{David Leeb}
\affiliation{Institute of Sensors, Signals and Systems, Heriot-Watt University, Edinburgh EH14 4AS, UK}
\email{db330@hw.ac.uk}

\author[orcid=0000-0002-7903-3619,gname=Arwa,sname=Dabbech]{Arwa Dabbech}
\affiliation{Institute of Sensors, Signals and Systems, Heriot-Watt University, Edinburgh EH14 4AS, UK}
\email{a.dabbech@hw.ac.uk}

\author[orcid=0000-0002-6261-0328,gname=Laurent,sname=Jacques]{Laurent Jacques}
\affiliation{ISPGroup, INMA/ICTEAM, UCLouvain, 1348 Louvain-la-Neuve, Belgium}
\email{laurent.jacques@uclouvain.be}

\author[orcid=0000-0002-1658-0121,gname=Yves,sname=Wiaux]{Yves Wiaux}
\affiliation{Institute of Sensors, Signals and Systems, Heriot-Watt University, Edinburgh EH14 4AS, UK}
\email[show]{y.wiaux@hw.ac.uk}

\begin{abstract}
Synthesis imaging by radio interferometry (RI) is a powerful technique in astronomy, deploying antenna arrays to observe the radio sky with otherwise inaccessible angular resolution and sensitivity. Ambitious science goals for astrophysics and cosmology have driven the development of a new generation of arrays with higher specifications. The resulting data deluge places severe pressure on the storage and transfer capacities of telescope pipelines. Compression techniques delivering drastic dimensionality reduction of the raw visibility data down to the size of the images to be formed, without loss of information, would enable reducing the associated energy consumption and economic cost by orders of magnitude. 
Here we revisit our recent ``Modulated Rank-One Projection'' (MROP) technique for dimensionality reduction throughout the RI data lifecycle, rooted in sketching and compressive sensing theory. We provide a new perspective on MROP by introducing the ``RAndom PHased Array'' (RAPHA) concept, whereby a physical array with many antennas, short time averaging, and narrow frequency averaging is projected onto a virtual array with fewer antennas, longer time averaging, and wider frequency averaging.
We further extend the framework to monochromatic imaging from multi-frequency-channel data.
We validate RAPHA for imaging with the uSARA optimisation algorithm and R2D2, a learned version of CLEAN, in simulation and with uSARA on real observations from the Very Large Array and MeerKAT. Results demonstrate RAPHA's potential to compress the data to the order of the image size, well beyond the state-of-the-art baseline-dependent averaging (BDA) approach, without loss of reconstruction quality.
\end{abstract}


\section{Introduction}
\label{sec:intro}

Data acquisition in radio interferometry (RI) relies on an array of strategically placed antennas measuring a noisy and non-uniform partial coverage of the spatial Fourier domain of the image of interest, \ie the region of the celestial sphere within the instrument's field of view. Each antenna pair measures a \emph{visibility}, an entry of the signal covariance matrix given by the correlation of the incoming electric fields from the radio source. By virtue of the van Cittert--Zernike theorem \citep{thompson17}, under simplifying assumptions, the visibility function is the Fourier transform of the sky surface brightness. 
Ambitious science goals for astrophysics and cosmology have driven the development of a new generation of arrays, extending over larger distances, with larger collecting areas and wider frequency bandwidths, targeting otherwise inaccessible angular resolution and sensitivity regimes. 

Future arrays such as the \emph{Square Kilometre Array} \citep[SKA;][]{scaife20} will increase not only the number of antennas, from 64 antennas for the SKA precursor MeerKAT~\citep{asad21meerkat} to 197 for SKA-MID, and from the $\sim$50 stations of the SKA pathfinder \emph{LOw-Frequency ARray}~\citep[LOFAR;][]{van2013lofar} to 512 stations in SKA-LOW, but also the numbers of observation frequency channels and integration time samples, all of which multiply the visibility data volume.
Modern arrays, such as MeerKAT and LOFAR, typically produce 
10\,TB-scale visibility data volumes,
with image sizes up to 100 times smaller than the data in the case of LOFAR, and 1000 for MeerKAT. 
SKA data will routinely reach 10\,PB scale for SKA-LOW and 100\,PB for SKA-MID, up to 1000 times larger than their images \citep{scaife20} and up to four orders of magnitude higher than those of MeerKAT and LOFAR. 
The resulting data deluge places severe pressure on telescope pipelines across the data lifecycle, from acquisition to image formation. 
While raw visibility data are systematically preserved for LOFAR and MeerKAT, they will not be retained by the SKA beyond the image products, precluding re-processing with new calibration and imaging techniques.

Compression techniques that drastically reduce the data dimensionality, without loss of information, down to the order of the image size would thus be transformative, making it affordable to retain the data alongside the image products. The image size can be understood as the number of degrees of freedom of the image formation inverse problem.
Furthermore, the observed visibility data are often corrupted by instrumental and propagation effects, which can be direction-independent effects (DIEs), such as antenna-based complex gains arising from the receiver electronics, or direction-dependent effects (DDEs), such as antenna primary-beam patterns, pointing errors and ionospheric phase screens. These effects enter the measurement operator, which encapsulates the forward data model used by image formation algorithms, as calibration variables. Preserving the information thus also requires the compression to be calibration-friendly, so that calibration variables can still be estimated from the compressed data, ideally jointly with the image \citep{salvini2014fast,repetti2017non,dabbech21,chen2025interlaced}. 

Existing compression techniques fall short on both counts. Baseline-dependent averaging \citep[BDA;][]{cotton2009effects,wijnholds18,Atemkeng2018}, the state of the art in RI data compression, exploits the Fourier oversampling of the classical time and frequency integration, larger at low spatial frequencies, by averaging more visibilities on shorter baselines. Each averaged visibility is approximated by a single Fourier sample at the averaged spatial frequency, which keeps the non-uniform Fourier data model unchanged and the smearing below a prescribed tolerance, but limits the compression to about an order of magnitude. As the averaging is not modelled in the measurement operator, neither is its interplay with the calibration variables \citep{smirnov2011revisiting}, which thus cannot be applied to the averaged data, severely complicating joint calibration and imaging \citep{salvoni2022calibration}. Quantisation-based approaches, such as Dysco's dynamic non-linear compression \citep{offringa2016compression} and MGARD, offering error control \citep{gong2023mgard,dodson2025optimising}, reduce the number of bits per visibility rather than the number of visibilities. They are complementary to BDA, but lossy and similarly limited to about an order of magnitude. Finally, back-projecting the data onto the image domain to form the so-called \emph{dirty image} reaches the image size, but discards the information needed to estimate the calibration variables in the presence of DIEs and DDEs. Neither BDA nor the dirty-image approach is thus calibration-friendly.

The recent ``Modulated Rank-One Projection'' (MROP) technique \citep{leblanc2025mrop,leblanc2025a}, rooted in sketching and compressive sensing theory and so far developed for monochromatic intensity imaging from single-frequency-channel data, compresses the snapshot-wise visibility covariance matrix into a small number of random rank-one projections (ROPs), further compressed in time by trading snapshots for a small number of randomly-modulated averages (RMAs), thus exploiting the antenna and time dimensions. As its operator is linear and independent of the target image and of the calibration variables, MROP is both agnostic to the image formation algorithm and calibration-friendly. 

In this paper, we first extend MROP to multi-frequency-channel data through RMAs across frequency channels, so that the compression spans the antenna, time and frequency dimensions, all of which scale the data volume but not the image size.
We then introduce the ``RAndom PHased Array'' (RAPHA) concept, 
providing an intuitive instrumental interpretation of MROP as the projection of a physical array with many antennas, short time averaging, and narrow frequency averaging onto a virtual array with fewer antennas, longer time averaging, and wider frequency averaging. 

We validate RAPHA for monochromatic image formation from multi-frequency-channel observations, in simulation using two image formation algorithms: the optimisation-based uSARA \citep{repetti20,terris22} and the deep-learning paradigm R2D2 \citep{aghabiglou2025toward,aghabiglou24,dabbech2024cleaning}. We further validate RAPHA with uSARA on real observations of the quasar 3C\,273 with the \emph{Very Large Array} \citep[VLA;][]{thompson80vla} and of the field of the radio galaxy ESO\,137-006 with MeerKAT.
At the image size, RAPHA preserves the reconstruction quality obtained from uncompressed data, at an imaging cost increased by a small factor only. In our experiments, this corresponds to compression rates of about 30 to 80, five to twenty times those of the state-of-the-art BDA approach.

\begin{table}[t]
    \centering
    \begin{tabular}{ll}
		\hline\hline
		Notation                     & Definition                                                 \\
		\hline
		$\bs v$, $\bsmat A$ & \parbox[t]{0.7\columnwidth}{\raggedright bold italic vector, bold roman matrix} \\
		$\bs v_{p}$, $\bsmat A_{pq}$ & \parbox[t]{0.7\columnwidth}{\raggedright covariant (subscript) components} \\
		$[\bs v]^{p}$ & \parbox[t]{0.7\columnwidth}{\raggedright contravariant (superscript) component} \\
		$\upto M$ & \parbox[t]{0.7\columnwidth}{\raggedright set $\{1,\ldots,M\}$} \\
		$(a_q)_{q=1}^Q$ & \parbox[t]{0.7\columnwidth}{\raggedright ordered collection of $a_1,\ldots,a_Q$, stacked into a vector, or a matrix for two indices} \\
		$\conj{(\cdot)}$ & \parbox[t]{0.7\columnwidth}{\raggedright complex conjugate; conjugate transpose for vectors and matrices} \\
        $\adj{(\cdot)}$ & \parbox[t]{0.7\columnwidth}{\raggedright adjoint operator} \\
		$\norm{\cdot}{p}$ & \parbox[t]{0.7\columnwidth}{\raggedright $\ell_p$-norm, $p \geq 1$, $\norm{\bs x}{p} := (\sum_i |x_i|^p)^{1/p}$} \\
		$\mathbb E_{x}[\cdot]$ & \parbox[t]{0.7\columnwidth}{\raggedright expectation with respect to $x$} \\
		$\sim_\iid$ & \parbox[t]{0.7\columnwidth}{\raggedright independent and identically distributed as} \\
		$\diag(\bsmat A)$ & \parbox[t]{0.7\columnwidth}{\raggedright diagonal of $\bsmat A$ as a vector} \\
		$\bc T$ & \parbox[t]{0.7\columnwidth}{\raggedright strictly upper triangular part selection} \\
		$\bar{(\cdot)}$ & \parbox[t]{0.7\columnwidth}{\raggedright compressed counterpart, \eg $\bar Q < Q, \bar q \in \upto{\bar Q}$} \\
		\hline
    \end{tabular}
    \caption{Mathematical notation and conventions.}
    \label{tab:notation}
\end{table}
Table~\ref{tab:notation} summarises the mathematical notation and conventions adopted in this paper. 
The remainder of this paper is organised as follows.
Section~\ref{sec:ri_data_mrop} recalls the classical RI data model and the MROP technique.
Section~\ref{sec:rapha_acquisition} extends MROP to multi-frequency-channel data and introduces the RAPHA concept, Section~\ref{sec:rapha_imaging} the corresponding imaging models and algorithms, Section~\ref{sec:complexity} its computational cost and memory requirement, and Section~\ref{sec:implementation} the implementation of the measurement operators.
Sections~\ref{sec:sim} and~\ref{sec:real_data} report validation results in VLA simulation and on real VLA and MeerKAT observations, respectively, and Section~\ref{sec:conclusion} concludes.

\section{Classical and MROP data models}
\label{sec:ri_data_mrop}
We first recall the classical data model in RI acquisition, in which the antenna signals are correlated into covariance matrices whose entries are the visibilities. We then revisit the MROP technique, on which RAPHA builds, together with its two acquisition schemes, antenna-based and visibility-based.

\subsection{Classical data model}
\label{sec:classical}
An array of $Q$ antennas observes the sky over $B$ time snapshots indexed by $b \in \upto{B}$, and $K$ frequency channels indexed by $k \in \upto{K}$, with $I$ samples indexed by $i \in \upto{I}$ per snapshot and channel, \ie within each integration time and channel bandwidth.
A source direction has coordinates $\bs l = (l, m)$ in the plane tangent to the celestial sphere at the phase centre, and $n(\bs l) = \sqrt{1 - l^2 - m^2}$ along the line of sight.
The position of antenna $q$, in metres, has components $\bs r_q = (u_q, v_q)$ perpendicular to the line of sight and $w_q$ along it, their dependence on $b$ through Earth rotation being left implicit.
At sample $i$ of channel $k$ and snapshot $b$, the array receives a complex Gaussian electric field $E_{kb}(\bs l, i) \sim_\iid \mathcal{CN}(0, x(\bs l))$, independent across directions and samples, from the sky with power flux density distribution $x(\bs l)$, \ie the intensity image of interest, under the assumption of a flat spectrum.
In the absence of DDEs, the complex voltage of antenna $q$ reads
\begin{equation}
\begin{split}
    e_{qkb}(i) = \int_{\norm{\bs l}{2} < 1} & \frac{\ud^2\bs l}{n(\bs l)}\, E_{kb}(\bs l, i) \\
    & \times \exp\!\Big(\!-\frac{2\pi\im}{\lambda_k}\big(\bs l \cdot \bs r_q + w_q (n(\bs l) - 1)\big)\Big),
\end{split}
    \label{eq:antenna_voltage}
\end{equation}
where $\lambda_k$ is the wavelength of channel $k$, and $\ud^2\bs l / n(\bs l)$ is the solid-angle element \citep{thompson17}.
The measured voltage is typically corrupted by an additive zero-mean complex Gaussian system noise, independent across antennas and of the sky, which we keep implicit in the notation $e_{qkb}(i)$.

\begin{figure*}
\centering
\includegraphics[width=0.95\textwidth]{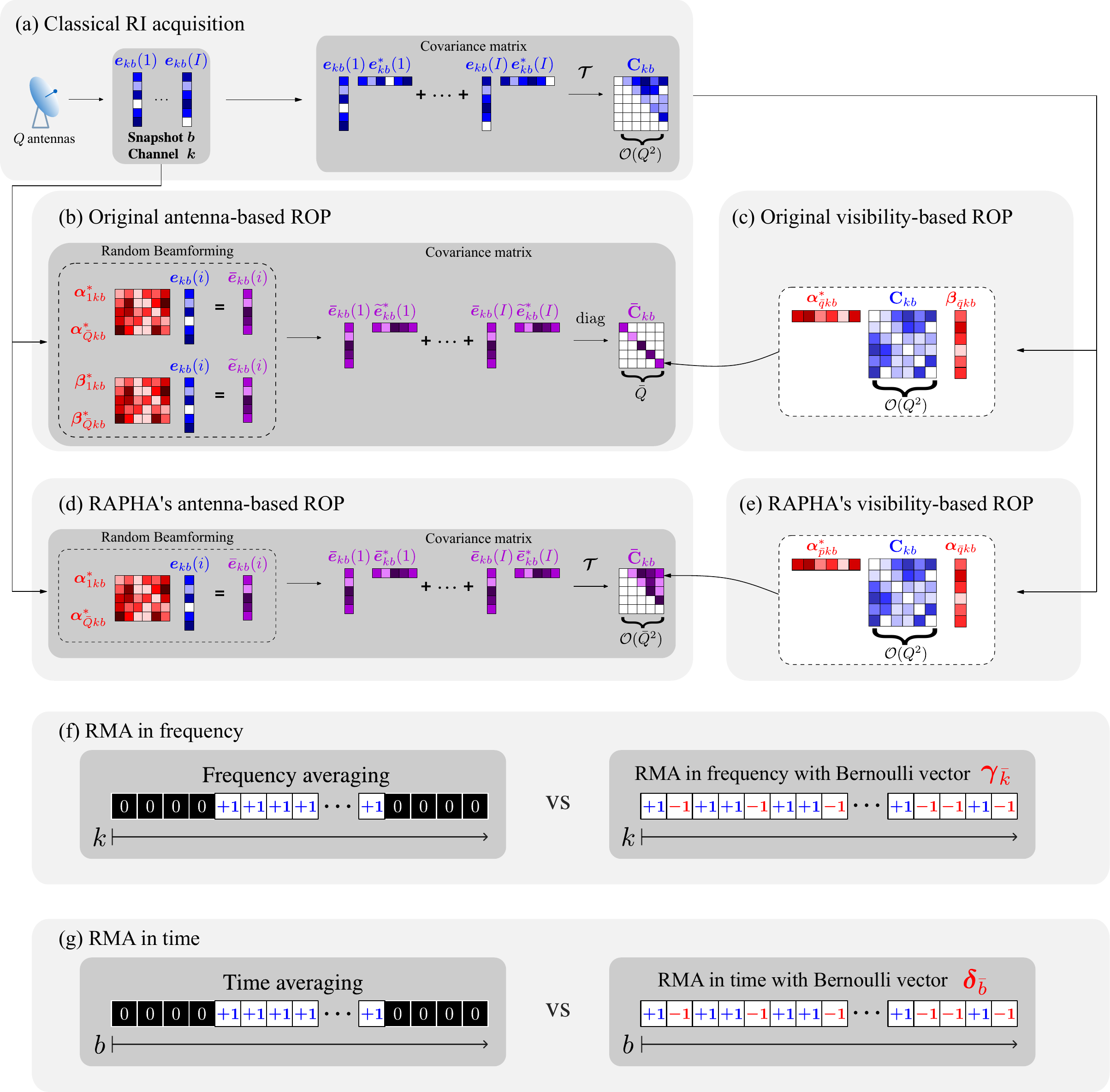}
\caption{Classical, MROP and RAPHA data models for acquisition at channel $k$ and snapshot $b$ (a--e), and RMAs across channels and snapshots (f, g). For MROP and RAPHA, the antenna-based (left) and visibility-based (right) acquisition schemes yield the same measurements, as indicated by the curved arrows.
(a) Classical: the antenna signals $e_{kb}(i)$ are correlated and integrated over the $I$ samples of a short time interval and narrow bandwidth into the upper triangular part of the covariance matrix $\bsmat C_{kb}$, giving $V=\mathcal O(Q^2)$ visibilities.
(b) MROP, antenna-based: two independent sets of $\bar Q$ beamforming vectors $\bs\alpha_{\bar qkb}$ and $\bs\beta_{\bar qkb}$ project the antenna signals onto $\bar{\bs e}_{kb}(i)$ and $\tilde{\bs e}_{kb}(i)$; the diagonal of their integrated cross-covariance gives $\bar Q$ ROPs, without forming $\bar{\bsmat{C}}_{kb}$; here $\bar Q$ counts measurements.
(c) MROP, visibility-based: each ROP is equivalently the projection of $\bsmat C_{kb}$ onto the rank-one matrix $\bs\alpha_{\bar qkb}\conj{\bs\beta_{\bar qkb}}$.
(d) RAPHA, antenna-based: a single set of $\bar Q$ beamforming vectors $\bs\alpha_{\bar qkb}$ defines random beamformers forming a virtual array of $\bar Q$ antennas, whose full covariance matrix $\bar{\bsmat C}_{kb}$ gives $\bar V=\mathcal O(\bar Q^2)$ virtual visibilities; here $\bar Q$ counts virtual antennas, not measurements.
(e) RAPHA, visibility-based: each virtual visibility is equivalently the projection of $\bsmat C_{kb}$ onto the rank-one matrix $\bs\alpha_{\bar pkb}\conj{\bs\alpha_{\bar qkb}}$, $\bar p<\bar q$, \ie an MROP measurement with a sketching pair drawn from the shared set.
(f, g) RMAs in frequency (time): plain averaging sums a contiguous group of channels (snapshots) with unit weights, whereas each of the $\bar K$ ($\bar B$) RMAs sums all channels (snapshots) with the random signs of a Bernoulli vector $\bs\gamma_{\bar k}$ ($\bs\delta_{\bar b}$), each channel keeping its own $uv$ coverage in the forward model. The final data volume is $\mathcal O(\bar Q\bar K\bar B)$ for MROP and $\mathcal O(\bar V\bar K\bar B)$ for RAPHA, against $\mathcal O(VKB)$ for the classical data model.}
\label{fig:acquisition}
\end{figure*}

In the classical data model, the correlator cross-correlates the signals of each antenna pair $(p, q)$ by integrating the $I$ samples. For $p \neq q$, the noise terms vanish in expectation. By the independence of the field across directions, the van Cittert--Zernike theorem \citep{vancittert34} gives
\begin{align}
    C_{pqkb} & = \mathbb{E}_{e}[e_{pkb}\conj{e}_{qkb}] \\
    & = \int_{\norm{\bs l}{2} < 1} \frac{\ud^2\bs l}{n(\bs l)}\, x(\bs l) \nonumber \\
    & \qquad \times \exp\!\big(\!-2\pi\im\, (\bs l \cdot \bs r_{pq} + w_{pq}(n(\bs l) - 1))\big) \label{eq:vcz} \\
    & \approx \frac{1}{I}\sum_{i=1}^{I} e_{pkb}(i)\, \conj{e}_{qkb}(i),
    \label{eq:covariance_estimate}
\end{align}
where $\bs r_{pq} = (\bs r_p - \bs r_q)/\lambda_k$ and $w_{pq} = (w_p - w_q)/\lambda_k$ are the baseline coordinates in units of wavelength, their dependence on the channel $k$ and the snapshot $b$ being left implicit. Equation~\eqref{eq:vcz} is thus the visibility at the $uv$ point $\bs r_{pq}$.
The correlator computes Equation~\eqref{eq:covariance_estimate} once per antenna pair $p < q$, \ie the strictly upper triangular part $\bc T\bsmat{C}_{kb}$ of the covariance matrix $\bsmat C_{kb} = (C_{pqkb})_{p=1,q=1}^{Q,Q}$, as depicted in Figure~\ref{fig:acquisition}(a), from which the lower triangular part is obtained by Hermitian symmetry.
The physical autocorrelations on the diagonal of $\bsmat C_{kb}$ are discarded, as they are dominated by the system noise, which, unlike for the cross-correlations, does not average out.

In Equation~\eqref{eq:vcz}, the sky is modulated by the $w$-term $\exp\!\big(\!-2\pi\im\, w_{pq}(n(\bs l) - 1)\big)$, a chirp-like phase arising from the non-coplanarity of the array, which is a known baseline-dependent DDE \citep{cornwell2008noncoplanar, dabbech2017w}.
For a narrow field of view, $l^2 + m^2 \ll 1$, the $w$-term reduces to unity, and each visibility is a Fourier component of the same sky.

The sampled $uv$ points of all antenna pairs, channels and snapshots together form the $uv$ coverage.
The full data volume of the classical RI acquisition thus scales as $\mathcal O(VKB)$, with $V = Q(Q-1)/2$ being the number of baselines.

\subsection{Revisiting the MROP technique}
\label{sec:mrop_technique}

The MROP technique \citep{leblanc2025mrop,leblanc2025a} reduces the dimensionality of a single-frequency-channel observation ($K=1$) in two successive linear steps. As the visibilities are linear measurements of an image of $N$ pixels, their information is bounded by $N$ degrees of freedom, however large the number $VB$ of visibilities. The aim of the compression is thus to bring the data size down to the order of $N$. ROPs act within each snapshot-wise covariance matrix $\bsmat C_b$, and RMAs act across snapshots.
MROP is most naturally introduced through \emph{antenna-based} acquisition, illustrated in Figure~\ref{fig:acquisition}(b) with the channel index $k$ dropped, where compression acts on the antenna signals before correlation.
Here and throughout, we adopt an Einstein summation convention for simplicity: an index appearing both in contravariant (superscript) and covariant (subscript) positions in different factors is summed over, the summation symbol being omitted. 

\paragraph{ROPs.}
The antenna-based acquisition scheme of MROP involves the correlation between pairs of random beams $\bar e_{\bar qb}(i)$ and $\tilde e_{\bar qb}(i)$, defined in Equation~\eqref{eq:mrop_beams} below. A phased array forms a beam by weighting each antenna signal with a phase delay and summing, the delays being chosen to steer the beam towards a target direction; the beams of MROP are formed by the same operation with \emph{random} phase delays, \ie by \emph{random beamforming}, as labelled in Figure~\ref{fig:acquisition}(b) \citep{leblanc2025a}. At each snapshot $b$, these $\bar Q$ pairs of random beams are formed using beamforming vectors $\bs\alpha_{\bar qb}, \bs\beta_{\bar qb} \in \mathbb C^Q$, the rows of the upper and lower red matrices of Figure~\ref{fig:acquisition}(b), consisting of i.i.d.\ random-phase components, $[\alpha_{\bar qb}]^p ,\, [\beta_{\bar qb}]^p \sim_\iid \bar Q^{-1/4} \exp(\im\, \mathcal U([0, 2\pi)))$, where $\mathcal U$ is the uniform distribution and $\bar Q^{-1/4}$ is a normalisation discussed below. The two beams of each pair are correlated and integrated over the $I$ samples, as the antenna signals are in Equation~\eqref{eq:covariance_estimate}, giving the antenna-based expression~\eqref{eq:mrop_ant} below. These correlations form the diagonal of the cross-covariance matrix $\bar{\bsmat C}_b$ of the two sets of beams in Figure~\ref{fig:acquisition}(b), whose off-diagonal entries, correlating unmatched beams, need not be computed. As the compression acts before correlation, $\bsmat C_b$ is never formed. Writing these beams as
\begin{equation}
    \bar e_{\bar qb}(i) = [\conj{\alpha_{\bar qb}}]^p e_{pb}(i), \qquad \tilde e_{\bar qb}(i) = [\conj{\beta_{\bar qb}}]^q e_{qb}(i),
    \label{eq:mrop_beams}
\end{equation}
and inserting them, together with Equation~\eqref{eq:covariance_estimate}, gives the equivalent \emph{visibility-based} expression~\eqref{eq:mrop_vis}, in terms of the classical covariance matrix $\bsmat C_b$ of Figure~\ref{fig:acquisition}(a):
\refstepcounter{equation}\label{eq:mrop_both}%
\begin{align}
    \bar C_{\bar q\bar qb} & = \mathbb{E}_{e}[\bar e_{\bar qb}\, \conj{\tilde e}_{\bar qb}]  \approx \frac{1}{I}\sum_{i=1}^{I} \bar e_{\bar qb}(i)\,  \conj{\tilde e}_{\bar qb}(i) \tag{\theequation, ant.} \label{eq:mrop_ant}\\
    & = [\conj{\alpha_{\bar qb}}]^p [\beta_{\bar qb}]^q C_{pqb} = \conj{\bs\alpha_{\bar qb}}\bsmat C_b\, \bs\beta_{\bar qb}. \tag{\theequation, vis.} \label{eq:mrop_vis}
\end{align}
Each correlation is thus a rank-one projection, ROP, of $\bsmat C_b$, \ie its projection onto the rank-one matrix $\bs \alpha_{\bar qb} \conj{\bs \beta_{\bar qb}}$ \citep{cai2015rop,chen2015exact}, with $\bs\alpha_{\bar qb}, \bs\beta_{\bar qb}$ now acting as sketching vectors, as depicted in Figure~\ref{fig:acquisition}(c), the curved arrow to Figure~\ref{fig:acquisition}(b) marking the equivalence of the two acquisition schemes. In visibility-based acquisition, the ROPs are computed as a post-correlation compression of the covariance matrices delivered by the standard correlator, retaining direct access to the visibilities and hence full compatibility with visibility weighting \citep{leblanc2025mrop}.
Normalised by $\bar Q^{-1/4}$, the $\bar Q$ ROPs preserve the Frobenius norm of the covariance matrix in expectation over the beamforming vectors, $\mathbb E_{\alpha,\beta}\left[\sum_{\bar q}|\bar C_{\bar q\bar qb}|^2\right] = \norm{\bsmat C_b}{\rm F}^2$. By Equation~\eqref{eq:mrop_both}, this holds in both acquisition schemes. This is a necessary condition for preserving the information in $\bsmat C_b$, on which the proof of a restricted isometry property (RIP) by \citet[Section~III and Appendix~D]{leblanc2025a} builds.

ROPs thus trade the baseline dependence of the data at each snapshot for $\bar Q$ projections. Gathering the $\bar Q$ ROPs of all $B$ snapshots defines the ``concatenated ROP'' (CROP) model, a compression scheme in its own right with data volume $\mathcal O(\bar QB)$. Acting within each snapshot, ROPs alone can reach the order of $N$ only with $\bar Q \simeq N/B$ projections per snapshot, a compression that grows with $B$ rather than exploiting the fact that all snapshots sample the same image, and CROP was indeed found to require about twice as many measurements as MROP to preserve reconstruction quality \citep{leblanc2025mrop}.

\paragraph{RMAs in time.}
The CROP data size thus still scales with the number of snapshots, whereas the $B$ snapshots sample the Fourier transform of the same image and carry at most its $N$ degrees of freedom.
Randomly-modulated averages, RMAs, therefore act across snapshots, trading the $B$ snapshots for $\bar B < B$ averages, using Bernoulli vectors $\bs \delta_{\bar b} \in \bar{B}^{-1/2}\{\pm 1\}^B$, $\bar{b} \in \upto{\bar B}$, \ie $[\delta_{\bar b}]^b \sim_\iid \bar{B}^{-1/2} \mathcal{U}(\pm1)$. Mirroring $\bar Q^{-1/4}$ for the ROPs, the normalisation $\bar B^{-1/2}$ makes the $\bar B$ RMAs preserve the norm of the CROP measurements in expectation over the $\bs\delta_{\bar b}$. As illustrated in Figure~\ref{fig:acquisition}(g), each RMA combines all snapshots with random signs (right), whereas plain time averaging combines a contiguous group of snapshots with unit weights (left). The data volume is thereby reduced from $\mathcal O(VB)$ to $\mathcal O(\bar Q\bar B)$, with $\bar B$ chosen so that $\bar Q\bar B$ is of the order of $N$, independently of $B$. The RMA step is identical in the antenna-based and visibility-based acquisition schemes.

\paragraph{MROP data model.}
Both steps are encapsulated jointly in the MROP data model:
\begin{equation}
    z_{\bar q\bar b} = [\delta_{\bar b}]^{b}\, \bar{C}_{\bar q \bar q b}.
    \label{eq:mrop}
\end{equation}

On the theory side, the MROP operator was demonstrated to satisfy a variant of the RIP \citep{chen2015exact}, the ${\rm RIP}_{\ell_2/\ell_1}$, in the asymptotic ``integrated ROP'' regime (\ie summing CROPs across snapshots) under a sparse image model, with sample complexity scaling with the image sparsity \citep{leblanc2025a}. On the statistical side, a key result of \citet{leblanc2025mrop} is that the randomness of the ROPs and RMAs \emph{preserves} the i.i.d.\ Gaussian nature of the noise on the final measurements, up to a global rescaling of the visibility weights, irrespective of the weighting scheme---natural, uniform or Briggs. Empirically, extensive simulations with the VLA and MeerKAT, together with a real-data proof of concept on VLA observations of 3C\,273, established that a number of MROP measurements of the order of the image size, $\bar Q \bar B \simeq N$, \ie of the number of degrees of freedom of the image formation problem, suffices to preserve the reconstruction quality obtained from uncompressed data \citep{leblanc2025mrop}. The computational time per imaging iteration remained less than twice that of imaging from uncompressed data.

\section{MROP extension and RAPHA concept}
\label{sec:rapha_acquisition}
We first extend MROP to multi-frequency-channel data by inserting a third compression step, RMAs in frequency, between the two steps of Section~\ref{sec:mrop_technique}. We then introduce the RAPHA concept, in which the sketching vectors are shared across projections so as to form a random phased array. Both the extended MROP and RAPHA data models inherit the calibration-friendliness and the two acquisition schemes of MROP. RAPHA is the data model that will be considered in the experiments of Sections~\ref{sec:sim} and~\ref{sec:real_data}.

\subsection{MROP extension to multi-frequency-channel data}
\label{sec:mrop_freq}
With $K>1$ channels, the random beams of Section~\ref{sec:mrop_technique} are formed at each channel $k$ and snapshot $b$, with beamforming vectors $\bs\alpha_{\bar qkb}, \bs\beta_{\bar qkb}$ held fixed over the $I$ samples and drawn independently across channels and snapshots, yielding the ROPs $\bar C_{\bar q\bar qkb} = [\conj{\alpha_{\bar qkb}}]^p [\beta_{\bar qkb}]^q C_{pqkb}$. Figure~\ref{fig:acquisition}(b, c) depicts this step at a given pair $(k,b)$. As the $K$ channels sample the Fourier transform of the same monochromatic image, they increase the data size but not the $N$ degrees of freedom. Mirroring the temporal step, the $K$ channels are then traded for $\bar K < K$ RMAs, by projection onto Bernoulli vectors $\bs\gamma_{\bar k} \in \bar K^{-1/2}\{\pm1\}^K$, $\bar k \in \upto{\bar K}$, \ie $[\gamma_{\bar k}]^k \sim_\iid \bar{K}^{-1/2}\mathcal{U}(\pm1)$, as depicted in Figure~\ref{fig:acquisition}(f). Like $\bar B^{-1/2}$ in time, the normalisation $\bar K^{-1/2}$ preserves the norm of the ROPs in expectation over the $\bs\gamma_{\bar k}$. Inserting this step in Equation~\eqref{eq:mrop} yields the extended MROP data model,
\begin{equation}
	z_{\bar q\bar k\bar b} = [\delta_{\bar b}]^{b} [\gamma_{\bar k}]^{k}\, \bar C_{\bar q\bar qkb},
	\label{eq:mrop_freq}
\end{equation}
which reduces the data volume from $\mathcal O(VKB)$ to $\mathcal O(\bar Q\bar K\bar B)$. Since Equation~\eqref{eq:mrop_freq} reduces to Equation~\eqref{eq:mrop} for $K=1$, we refer to this data model simply as MROP in what follows.

As the data of all channels are concatenated into a single monochromatic imaging problem, which will be detailed in Section~\ref{sec:rapha_imaging}, each RMA in frequency combines Fourier samples of the same image, each channel retaining its own $uv$ coverage in the forward model. As contrasted in Figure~\ref{fig:acquisition}(f), plain frequency averaging instead assigns a single $uv$ point to a group of channels, inducing bandwidth smearing, \ie a radial blurring of the image that grows with distance from the phase centre. Because the frequency step is confined to a single snapshot, it can be applied on the fly across snapshots, in both acquisition schemes, as the $K$ channels of each snapshot are delivered. Treating channels as additional snapshots, and applying RMAs over a flattened $KB$ axis, would lose this property and discard the distinct structure of the two axes.

\subsection{Random phased array concept}
\label{sec:rapha_model}
As seen in Section~\ref{sec:mrop_technique}, the beams correlated by MROP result from random beamforming. The RAPHA concept sheds light on MROP by taking this reading literally, using $\bar Q < Q$ random beamformers as the antennas of a \emph{virtual} array, a random phased array whose covariance is then compressed by RMAs in frequency and time.

\paragraph{Virtual array.}
MROP draws a fresh pair of beamforming vectors for each of its $\bar Q$ beam pairs and correlates only matched beams. RAPHA instead draws, at each channel $k$ and snapshot $b$, a single set of $\bar Q$ beamforming vectors $\bs\alpha_{\bar qkb} \in \mathbb C^Q$, the rows of the single red matrix of Figure~\ref{fig:acquisition}(d), with i.i.d.\ random-phase components $[\alpha_{\bar qkb}]^q \sim_\iid \bar V^{-1/4} \exp(\im\, \mathcal U([0, 2\pi)))$, and correlates every pair of beams. In antenna-based acquisition, these beamformers map the antenna signals $\bs e_{kb}(i)$ to the virtual antenna signals $\bar e_{\bar qkb}(i)$, defined in Equation~\eqref{eq:rapha_signals} below and gathered in $\bar{\bs e}_{kb}(i) \in \mathbb C^{\bar Q}$. These are correlated and integrated over the $I$ samples, as the antenna signals are in Equation~\eqref{eq:covariance_estimate}, into the virtual covariance matrix $\bar{\bsmat C}_{kb} \in \mathbb C^{\bar Q\times\bar Q}$, accumulated as outer products, like $\bsmat C_{kb}$ in Figure~\ref{fig:acquisition}(a), giving the antenna-based expression~\eqref{eq:rapha_ant} below. This virtual covariance takes the place of the MROP cross-covariance, hence the shared symbol $\bar{\bsmat C}$. Writing these virtual antenna signals as
\begin{equation}
    \bar e_{\bar qkb}(i) = [\conj{\alpha_{\bar qkb}}]^q e_{qkb}(i),
    \label{eq:rapha_signals}
\end{equation}
and inserting them, together with Equation~\eqref{eq:covariance_estimate}, gives the equivalent visibility-based expression~\eqref{eq:rapha_vis}:
\refstepcounter{equation}%
\begin{align}
    \bar C_{\bar p\bar qkb} & = \mathbb{E}_{e}[\bar e_{\bar pkb}\, \conj{\bar e}_{\bar qkb}] \approx \frac{1}{I}\sum_{i=1}^{I} \bar e_{\bar pkb}(i)\, \conj{\bar e}_{\bar qkb}(i) \tag{\theequation, ant.} \label{eq:rapha_ant}\\
    & = [\conj{\alpha_{\bar pkb}}]^p [\alpha_{\bar qkb}]^q C_{pqkb} = \conj{\bs\alpha_{\bar pkb}}\bsmat C_{kb}\, \bs\alpha_{\bar qkb}. \tag{\theequation, vis.} \label{eq:rapha_vis}
\end{align}
Each virtual visibility is thus a ROP of $\bsmat C_{kb}$, \ie an MROP measurement with sketching pair $(\bs\alpha_{\bar pkb}, \bs\alpha_{\bar qkb})$ drawn from the shared set, as depicted in Figure~\ref{fig:acquisition}(e), mirroring Figure~\ref{fig:acquisition}(c). Unlike the cross-covariance of MROP, $\bar{\bsmat C}_{kb}$ correlates a single set of signals with itself and is thus Hermitian, so that only its strictly upper triangular part $\bc T \bar{\bsmat C}_{kb} \in \mathbb C^{\bar V}$, \ie $\bar p < \bar q$, is retained (arrow $\bc T$ in Figure~\ref{fig:acquisition}(d)). The $\bar Q$ beamformers thus deliver $\bar V = \bar Q(\bar Q-1)/2 = \mathcal O(\bar Q^2)$ virtual visibilities per channel and snapshot, against $\bar Q$ ROPs for MROP. Following Section~\ref{sec:mrop_technique}, the normalisation $\bar V^{-1/4}$, in place of $\bar Q^{-1/4}$, accounts for these $\bar V$ measurements per covariance matrix, so that the Frobenius norm of $\bsmat C_{kb}$ is again preserved in expectation.

\paragraph{RAPHA data model.}
Applying the RMAs in frequency and time of Section~\ref{sec:mrop_freq}, identical in both acquisition schemes, to the virtual visibilities yields the RAPHA data model, \ie Equation~\eqref{eq:mrop_freq} with the ROPs $\bar C_{\bar q\bar qkb}$ replaced by the virtual visibilities $\bar C_{\bar p\bar qkb}$, $\bar p < \bar q$:
\begin{equation}
	\bar C_{\bar p\bar q\bar k\bar b} = [\delta_{\bar b}]^{b} [\gamma_{\bar k}]^{k}\, \bar C_{\bar p\bar qkb}.
	\label{eq:rapha}
\end{equation}
Unlike the virtual visibilities $\bar C_{\bar p\bar qkb}$, the compressed measurements $\bar C_{\bar p\bar q\bar k\bar b}$ carry barred channel and snapshot indices, and can be read as visibilities of the virtual array under long time and wide frequency averaging.

As the beamformers are drawn independently across channels and snapshots, the virtual array changes from one channel and snapshot to the next, diversifying the measurements so that they are not repeated across channels and snapshots. The physical array, with many antennas, short time averaging and narrow frequency averaging, is thus projected onto a virtual array with fewer antennas, longer time averaging and wider frequency averaging. This interpretation is instrumental rather than geometric: virtual antennas have no position, and each virtual visibility mixes all physical baselines rather than sampling a single point of the $uv$ plane.

Unlike the physical autocorrelations removed in Section~\ref{sec:classical}, the virtual autocorrelations $\bar p = \bar q$ are combinations of physical cross-correlations, and thus carry information at non-zero spatial frequencies. They are nonetheless discarded, since each involves the same beamforming vector twice, whereas every retained measurement then involves two distinct beamforming vectors, as in MROP, a property that will be used in Section~\ref{sec:rapha_data_model} to carry the noise statistics of MROP over to RAPHA. Their loss is moreover marginal, as they are real-valued and account for only $\bar Q$ of the $\bar Q^2$ entries.

Denoting by $D = VKB$ and $\bar D = \bar V \bar K \bar B$ the numbers of complex values before and after compression, RAPHA reduces the data size from $\mathcal O(D)$ to $\mathcal O(\bar D)$, tunable down to any value $\bar D \leq D$, the target being of the order of $N$. Compression is quantified via the compression rate $D/\bar D$ and the data-to-image-size ratio $\bar D/N$. 
As for CROP in Section~\ref{sec:mrop_technique}, random beamforming alone, acting within each channel and snapshot, would require $\bar V \simeq N/(KB)$ to reach the order of $N$, which is impossible when $KB > N$, as can occur for observations with many channels and snapshots. On the other hand, the RMAs, acting across channels and snapshots, make $\bar D$ tunable to the order of $N$ independently of $K$ and $B$.
As for MROP, antenna-based acquisition never forms $\bsmat C_{kb}$, so that only $\mathcal O(\bar Q^2)$ rather than $\mathcal O(Q^2)$ correlations are computed, whereas visibility-based acquisition of Equation~\eqref{eq:rapha_vis} compresses the visibilities delivered by a standard correlator, $\bsmat C_{kb}$ being assembled from them by Hermitian completion.

\section{Imaging with RAPHA}
\label{sec:rapha_imaging}
Having introduced the RAPHA data model for compressed acquisition in Section~\ref{sec:rapha_acquisition}, we now turn to image formation from RAPHA-compressed data. Image formation aims to build accurate estimates of the sky surface brightness from the available data, at a computational cost that remains practical at the data volumes of the next-generation arrays discussed in Section~\ref{sec:intro}. We only detail here the elements specific to this work, namely the multi-frequency-channel data, the RMAs in frequency and the shared beamforming vectors of RAPHA, and refer the reader to Sections~2.3 and~3.2.2 of \citet{leblanc2025mrop} for the visibility weighting in both antenna- and visibility-based acquisition schemes, to Section~3.2.3 for the derivation of the noise statistics of the compressed measurements, and to Section~7.2 for the handling of flagged visibilities. As the data of all channels are concatenated into a single monochromatic imaging problem, these single-frequency-channel results apply channel-wise without loss of generality.

\subsection{Classical imaging model}
\label{sec:classical_imaging}
Stacking the acquired visibilities of Equation~\eqref{eq:covariance_estimate} over all channels and snapshots gives the data vector $\bs y = (\bc T \bsmat C_{kb})_{k=1,b=1}^{K,B} \in \mathbb C^{D}$, with $D = VKB$. Denoting by $\bs x \in \mathbb{R}^N_+$ the unknown intensity image of interest discretised on $N$ pixels, assumed constant across the observed frequency band, the visibility data vector follows the linear model:
\begin{equation}
    \bs{y} = \bsmat{\Phi}\bs x + \bs{n},
    \label{eq:ri_data_model}
\end{equation}
where $\bs n \in \mathbb C^{D}$ is an additive complex Gaussian noise vector with i.i.d.\ zero-mean entries of variance $\tau^2$. The measurement operator $\bsmat\Phi : \mathbb{R}^N \rightarrow \mathbb{C}^{D}$ models the incomplete Fourier sampling using the non-uniform fast Fourier transform \citep[NUFFT;][]{fessler2003nonuniform} such that $\bsmat\Phi = \bsmat{GFZ}$, where $\bsmat G$ is a sparse degridding (interpolation) matrix, $\bsmat F$ is the 2D discrete Fourier transform on an oversampled grid, and $\bsmat Z$ zero-pads the image onto that grid and corrects for the interpolation kernel. Recovering $\bs x$ from $\bs y$ is ill-posed, as the $uv$ coverage samples the Fourier domain of the image only partially and non-uniformly, and the data are corrupted by noise.

For wide fields of view, the $w$-term must be modelled in $\bsmat\Phi$, which can be achieved by (i) $w$-projection, via convolution of the NUFFT interpolation kernel with visibility-dependent kernels in the Fourier plane, embedded in $\bsmat G$ \citep{cornwell2008noncoplanar,dabbech2017w}, by (ii) $w$-stacking, \ie partitioning the visibilities into stacks of $w$-bins, each modulated by its own $w$-term in the image domain before the NUFFT \citep{offringa2014wsclean}, as will be detailed in Section~\ref{sec:impl_wstack}, or by (iii) hybrid approaches combining the two \citep{dabbech2022first}.

Calibration variables can be embedded in $\bsmat{\Phi}$. DIEs enter as elementwise (diagonal) gain corrections applied to the model visibilities, while DDE estimates can be included as visibility-dependent convolution kernels in $\bsmat G$, similarly to $w$-projection \citep{dabbech21}.

\subsection{RAPHA imaging model}
\label{sec:rapha_data_model}

We denote by $\bsmat R : \mathbb C^{D} \rightarrow \mathbb C^{\bar D}$ the RAPHA compression operator, which maps the visibility vector $\bs y$ to the vector of compressed measurements. As Equation~\eqref{eq:rapha} is written for tensors, $\bsmat R$ proceeds in three steps. First, $\bs y$ is reshaped into the tensor $\bc C = (C_{pqkb}) \in \mathbb C^{Q\times Q\times K\times B}$, each visibility being placed at the entry $(p,q,k,b)$, $p<q$, of its baseline, channel and snapshot, the lower triangle being completed by Hermitian symmetry, $C_{qpkb} = \conj{C_{pqkb}}$, and the diagonal set to zero, thereby inverting the operation $\bc T$ of Section~\ref{sec:classical}. Second, each covariance matrix $\bsmat C_{kb}$ is projected onto the virtual array, giving the virtual visibilities $\bar C_{\bar p\bar qkb} = \conj{\bs\alpha_{\bar pkb}}\bsmat C_{kb}\,\bs\alpha_{\bar qkb}$ of Equation~\eqref{eq:rapha_vis}, which the RMAs in frequency and time of Equation~\eqref{eq:rapha} then combine into the tensor of compressed measurements $(\bar C_{\bar p\bar q\bar k\bar b}) \in \mathbb C^{\bar Q\times\bar Q\times\bar K\times\bar B}$. Third, the entries $\bar p<\bar q$ of this tensor are retained and stacked, in a fixed index order, into the vector $\bsmat R\bs y \in \mathbb C^{\bar D}$. The RAPHA imaging model follows by appending the linear operator $\bsmat R$ onto the classical measurement operator $\bsmat\Phi$ in Equation~\eqref{eq:ri_data_model}:
\begin{equation}
    \bsmat R \bs y = \bsmat R (\bsmat\Phi \bs x + \bs n).
    \label{eq:rapha_data_model}
\end{equation}
This imaging model holds for both the antenna- and visibility-based acquisition schemes of RAPHA, which, as shown in Section~\ref{sec:rapha_model}, yield the same measurements. As $\bar D \leq D$, recovering $\bs x$ from $\bsmat R\bs y$ is at least as ill-posed.

As recalled in Section~\ref{sec:mrop_technique}, the randomness of the ROPs and RMAs preserves the i.i.d.\ Gaussian nature of the noise \citep{leblanc2025mrop}, the covariance of the modified noise $\bsmat R \bs n$ being proportional to the identity in expectation over the random beamforming vectors and the Bernoulli vectors of the RMAs.
The proof established for MROP's independent pairs $(\bs\alpha_{\bar qb}, \bs\beta_{\bar qb})$ directly generalises to RAPHA. Since the virtual autocorrelations are discarded, each retained measurement involves two distinct beamforming vectors $\bs\alpha_{\bar pkb}$ and $\bs\alpha_{\bar qkb}$, $\bar p \neq \bar q$, so that, as in MROP, the two beamforming vectors of each measurement are independent.
A single global rescaling of the visibility weights is required for the noise to retain the variance $\tau^2$, irrespective of the weighting scheme. As the $uv$ coverage samples short baselines more densely, natural weighting, which weights all visibilities equally, maximises sensitivity but emphasises low spatial frequencies, at the cost of resolution. Uniform weighting instead compensates for the local $uv$ density, enhancing resolution at the cost of sensitivity, and Briggs weighting provides a trade-off between the two.

Because $\bsmat R$ is linear and modelled explicitly in the measurement operator $\bsmat R\bsmat\Phi$, the compressed data follow a linear model of the same form as the classical one, with $\bsmat R\bsmat\Phi$ in place of $\bsmat\Phi$ and, after this rescaling, the same noise statistics. RAPHA is therefore calibration-friendly by construction, as calibration variables can be injected in $\bsmat\Phi$ across the DIE- and/or DDE-calibration and imaging process, in contrast with BDA and dirty-image compression. It is also agnostic to the image formation algorithm. Any algorithm that uses the data only through the measurement operator and its adjoint applies to RAPHA-compressed data by simply replacing $\bsmat\Phi$ with $\bsmat R\bsmat\Phi$, data-driven algorithms being trained on RAPHA-compressed data.

\subsection{Image formation algorithms}
\label{sec:algos}
As image formation is ill-posed for both imaging models, regularisation, \ie prior information on the sky, is essential to accurately estimate the image.

The standard image formation algorithm in RI is CLEAN \citep{hogbom1974aperture,schwab1984relaxing,cornwell2008multiscale}. CLEAN alternates minor cycles and major cycles. In the minor cycles, point-like components (or multiscale components in its multiscale variant) are greedily identified at the peaks of the residual dirty image and subtracted, after convolution with the point-spread function (PSF). The residual dirty image is the back-projection onto the image domain of the difference between the data and those predicted from the current image estimate. In the major cycles, this residual dirty image is recomputed from the data through the measurement operator and its adjoint. Although computationally efficient, CLEAN is a greedy procedure that minimises no explicit objective, and its prior, a sparse set of point-like or multiscale components, is only implicitly enforced. Its final image, the component model convolved with a restoring beam plus the residual dirty image, is limited in resolution and dynamic range, as shown by comparisons with more advanced algorithms \citep{dabbech2022first,wilber2023scalable,dabbech2024cleaning}.

To evaluate our compression method, we therefore consider two more advanced image formation algorithms in the field, the uSARA optimisation algorithm, which injects an explicit sparsity-based regularisation, and the R2D2 deep-learning paradigm, which builds on the iterative structure of CLEAN with an implicit learned regularisation encoded within a series of deep neural networks (DNNs). We present them here in their RAPHA versions, built on the RAPHA imaging model of Equation~\eqref{eq:rapha_data_model}. Like CLEAN, both enforce data fidelity through the residual dirty image of the current image estimate $\bs x$, $\bs x_{\rm r} = \bs x_{\rm d} - \mathrm{Re}\{\adj{\bsmat\Phi}\adj{\bsmat R}\bsmat R\bsmat\Phi\bs x\}$. Here, $\bs x_{\rm d} = \mathrm{Re}\{\adj{\bsmat\Phi}\adj{\bsmat R}\bsmat R\bs y\}$ is the dirty image. Their classical and BDA counterparts follow by replacing $\bsmat R \bsmat\Phi$ with the corresponding measurement operator, the classical imaging model of Equation~\eqref{eq:ri_data_model} amounting to dropping $\bsmat R$ altogether. These counterparts provide the benchmarks against which RAPHA will be validated in Sections~\ref{sec:sim} and~\ref{sec:real_data}.

\paragraph{uSARA.}
The unconstrained Sparsity Averaging Reweighted Analysis algorithm \citep[uSARA;][]{repetti20,terris22} relies on a handcrafted prior combining non-negativity with average sparsity in a redundant wavelet dictionary $\bsmat\Psi$, concatenating the first eight Daubechies wavelets and the Dirac basis. Sparsity is promoted by the log-sum penalty $\rho \sum_j \log(\rho^{-1}|(\adj{\bsmat\Psi}\bs x)_j| + 1)$, a non-convex approximation of the $\ell_0$-norm, where $\rho > 0$ is a regularisation parameter. Together with the non-negativity constraint, this penalty defines the regulariser $\mathcal R$, and the image is estimated as a minimiser of the sum of a data-fidelity term and this regularisation term,
\begin{equation}
    \hat{\bs x} = \underset{\bs x \in \mathbb R^N}{\arg\min}\ \tfrac{1}{2} \norm{\bsmat R \bsmat\Phi \bs x - \bsmat R \bs y}{2}^2 + \eta\, \mathcal R(\bs x),
    \label{eq:usara}
\end{equation}
with $\eta > 0$ a second regularisation parameter, balancing data fidelity and regularisation. This non-convex problem is addressed by a reweighting algorithm, solving a sequence of convex minimisation problems in which the log-sum penalty is replaced by a weighted $\ell_1$-norm, with weights $\rho/(\rho + |(\adj{\bsmat\Psi}\bs x)_j|)$ computed from the solution of the previous problem. Each convex problem is solved by a Forward--Backward algorithm, alternating a gradient step on the data-fidelity term and a proximal step on the regularisation term. Both regularisation parameters are set via the heuristic of \citet{terris22}, with $\rho$ set to the estimated noise level in the wavelet domain and $\eta$ derived from it.

\paragraph{R2D2.}
The ``Residual-to-Residual DNN series for high-Dynamic-range imaging'' paradigm \citep[R2D2;][]{aghabiglou24,aghabiglou2025toward,dabbech2024cleaning} forms the image iteratively through a series of $S$ DNNs $(\mathcal N_{\bs\theta_s})_{s=1}^S$, with learned parameters $\bs\theta_s$. Starting from $\bs x^{(0)} = \bs 0$, each network takes as input the current image estimate $\bs x^{(s-1)}$ and its normalised residual dirty image $\kappa\,\bs x_{\rm r}^{(s-1)}$, \ie $\kappa\,\bs x_{\rm r}$ with $\bs x = \bs x^{(s-1)}$. The normalisation factor $\kappa$ ensures that the peak value of the PSF, \ie the dirty image of a unit point source at the phase centre, is equal to 1, a conventional normalisation in RI imaging. Each network outputs a residual correction:
\begin{equation}
    \bs x^{(s)} = \big[\bs x^{(s-1)} + \mathcal N_{\bs\theta_s}(\kappa\,\bs x_{\rm r}^{(s-1)}, \bs x^{(s-1)})\big]_{+},
    \label{eq:r2d2}
\end{equation}
with $[\cdot]_+$ the projection of its argument onto the nonnegative orthant, the reconstruction being $\hat{\bs x} = \bs x^{(S)}$. The networks are trained sequentially, each on the image estimates and normalised residual dirty images produced by the previous ones, by minimising the training loss, the $\ell_1$-norm of the difference between its output estimate and the ground truth. R2D2 can thus be understood as a learned version of CLEAN, the residual dirty image being updated at each iteration as in the major cycles of CLEAN, while its minor cycles are replaced by the sequentially trained DNNs. Unlike uSARA, R2D2 involves no explicit regulariser, as the prior is learned implicitly by the DNNs from a training set pairing ground-truth images with simulated data, which also ties the DNNs to the observation setting and measurement operator they were trained for.

\begin{table*}
    \centering
    \caption[Cost]{Computational cost and memory requirement at acquisition and image formation, in $\mathcal O$ notation, without compression and with the dirty-image, BDA and RAPHA approaches. Imaging costs are given per application of the measurement operator and its adjoint, excluding the cost $2N\log_2 N$ of the FFT common to all approaches, with $J$ the support of the NUFFT interpolation kernel and $D_{\rm bda}$ the data size after BDA. Memory is counted in complex values, a real image of $N$ pixels counting for $N/2$.
    Example values are given for the VLA observation of 3C\,273 that will be presented in Section~\ref{sec:real_data_3c273}, with $V=351$ baselines, $B=3421$ snapshots, $K=64$ frequency channels, an image of size $N=1024\times1024$, $I=8~10^9$ samples per snapshot and channel assumed, and RAPHA compression to $\bar D/N = 1.00$ ($\bar Q=9$, $\bar K=22$, $\bar B=1324$); the FFT cost then amounts to $4~10^7$. These values illustrate orders of magnitude, blue and red indicating low and high values, respectively, and are rounded to the first significant digit.}
    \label{tab:cost}
    \setlength{\tabcolsep}{4.5pt}
    \begin{tabular}{lllrlr}
        \hline\hline
        Stage & Compression & \multicolumn{2}{c}{Computational cost} & \multicolumn{2}{c}{Memory requirement} \\
        \hline
        \multirow{5}{*}{Acquisition} & None & $IVKB$ & \textcolor{Myblue}{$6~10^{17}$} & $VKB$ & \textcolor{Myred}{$8~10^7$} \\
         & Dirty image & $IVKB+2N\log_2 N+JVKB$ & \textcolor{Myblue}{$6~10^{17}$} & $\max(V,N/2)$ & \textcolor{Myblue}{$5~10^5$} \\
         & BDA & $IVKB$ & \textcolor{Myblue}{$6~10^{17}$} & $D_{\rm bda}$ & \textcolor{Myred}{$2~10^7$} \\
         & RAPHA (antenna-based) & $I\bar{Q}QKB + I\bar{V}KB + \bar{V}\bar{K}KB + \bar{V}\bar{K}\bar{B}B$ & \textcolor{Myblue}{$5~10^{17}$} & $\bar{V}\bar{K}\bar{B}$ & \textcolor{Myblue}{$1~10^6$} \\
         & RAPHA (visibility-based) & $IVKB + \bar{V}VKB + \bar{V}\bar{K}KB + \bar{V}\bar{K}\bar{B}B$ & \textcolor{Myblue}{$6~10^{17}$} & $\max(V,\bar{V}\bar{K}\bar{B})$ & \textcolor{Myblue}{$1~10^6$} \\
        \hline
        \multirow{4}{*}{\shortstack[l]{Image\\formation}} & None & $JVKB$ & \textcolor{Myblue}{$2~10^{9}$} & $\max(VKB, N/2)$ & \textcolor{Myred}{$8~10^7$} \\
         & Dirty image & $2JVKB$ & \textcolor{Myblue}{$4~10^{9}$} & $\max(V,N/2)$ & \textcolor{Myblue}{$5~10^5$} \\
         & BDA & $JD_{\rm bda}$ & \textcolor{Myblue}{$5~10^{8}$} & $\max(D_{\rm bda}, N/2)$ & \textcolor{Myred}{$2~10^7$} \\
         & RAPHA & $JVKB + \bar{V}VKB + \bar{V}\bar{K}KB + \bar{V}\bar{K}\bar{B}B$ & \textcolor{Myblue}{$8~10^{9}$} & $\max(V,\bar{V}\bar{K}\bar{B}, N/2)$ & \textcolor{Myblue}{$1~10^6$} \\
        \hline
    \end{tabular}
\end{table*}

\section{Computational cost and memory requirement}
\label{sec:complexity}
Compression is beneficial only if the computational cost of applying it remains small compared to the storage and processing savings it delivers. This section quantifies this trade-off for RAPHA, at acquisition and at image formation, against the uncompressed data case and the dirty-image and BDA approaches. As in all experiments of Sections~\ref{sec:sim} and~\ref{sec:real_data}, we consider RAPHA compression down to the order of the image size and below, \ie $\bar D \lesssim N$. In this regime, and in line with the conclusions established for MROP by \citet{leblanc2025mrop}, RAPHA reduces memory by the full compression rate at an imaging cost of the order of that from uncompressed data and, in its antenna-based scheme, at an acquisition cost that can fall below that of correlating all antenna pairs, since the full $Q\times Q$ covariance is never formed. 

Table~\ref{tab:cost} reports the computational cost and memory requirement of each approach at acquisition and image formation. For illustration, numerical values are given for the 3C\,273 observation of Section~\ref{sec:real_data_3c273} compressed to $\bar D/N = 1$ ($\bar Q=9$, $\bar K=22$, $\bar B=1324$). Imaging costs are given per application of the measurement operator and its adjoint, with $J$ the support of the NUFFT interpolation kernel, and $D_{\rm bda}$ the data size after BDA, \ie the sum over baselines of the numbers of time-frequency samples retained after averaging. Memory is counted in complex values, a real image of $N$ pixels counting for $N/2$.

Without compression, as with the dirty-image and BDA approaches, the dominant cost is $\mathcal O(IVKB)$ for correlating the signals of each antenna pair over the $I$ samples of each channel and snapshot, as the three differ only in what is done with the visibilities once formed. RAPHA's visibility-based acquisition inherits this correlation cost, adding $\mathcal O(\bar VVKB)$ for the virtual covariance and $\mathcal O(\bar{V}\bar{K}KB + \bar{V}\bar{K}\bar{B}B)$ for RMAs in frequency and time, which are negligible in comparison. RAPHA's antenna-based acquisition instead never forms the $Q\times Q$ covariance: beamforming $Q$ antenna signals into $\bar Q$ virtual ones costs $\mathcal O(I\bar QQKB)$, and correlating them $\mathcal O(I\bar VKB)$, which together fall below the classical cost whenever $\bar QQ + \bar V < V$, as is the case in this example.

In terms of memory, virtual visibilities and RMAs being accumulated on the fly, RAPHA's intermediate storage is of the order of the compressed data size $\bar D$, \ie smaller than the uncompressed data size $D$ by the compression rate $D/\bar D$. In this example, this amounts to a reduction by a factor of $\sim70$ relative to uncompressed data, and of $\sim20$ relative to BDA-compressed data, without the loss of information incurred by the dirty image in the presence of DIEs and DDEs. The beamforming vectors $\bs\alpha$ and the Bernoulli vectors $\bs\gamma$ and $\bs\delta$ are not stored either, but regenerated on the fly from fixed random seeds, which avoids storing $\bar QQKB + \bar KK + \bar BB$ values, \ie about $6~10^7$ in this example, of the order of the uncompressed data size.

At image formation, all measurement operators share the $\mathcal O(2N\log_2 N)$ cost of the FFT on the zero-padded grid. RAPHA adds the ROP and RMA terms $\mathcal O(\bar VVKB + \bar V \bar K KB + \bar V\bar K\bar BB)$ to the classical $\mathcal O(JVKB)$. The projection term has the same form as the classical interpolation term, with the number $\bar V$ of virtual visibilities per channel and snapshot in place of the interpolation kernel support $J$. The RMA term in time, $\bar V\bar K\bar BB = \bar DB$, compares with the classical term $JVKB = JD$. RAPHA's imaging cost thus remains of the order of the classical one as long as $\bar V \lesssim J$ and $B \lesssim JD/\bar D$, \ie as long as the number of snapshots does not exceed $J$ times the compression rate. In this example, neither condition holds: $\bar V = 36$ exceeds $J = 25$, for the $5\times5$ interpolation kernel that will be detailed in Section~\ref{sec:impl_narrow}, and $B = 3421$ exceeds $JD/\bar D \simeq 1700$. RAPHA's imaging cost is therefore at most about 4.4 times the classical imaging cost. This upper bound neglects the operations common to both measurement operators, such as the FFT, which lower the actual ratio. For the MeerKAT observation that will be presented in Section~\ref{sec:real_data_meerkat}, with $\bar V = 210$, the same cost expressions give an upper bound of about 11, against which the measured imaging times will be compared in Section~\ref{sec:real_data}.

\section{Measurement operator implementation}
\label{sec:implementation}
This section details the implementation of the measurement operators $\bsmat\Phi$ and $\bsmat R\bsmat\Phi$ used in our experiments, first under the narrow-field-of-view approximation, then for wide fields of view with $w$-stacking, both under the assumption of a radio sky with flat spectrum. In each case, we also describe how the operators are parallelised across several GPUs. All operators are implemented in \texttt{PyTorch} and run in single precision on either CPU or GPU, the latter being used in all experiments. RAPHA codes are available in the \href{https://basp-group.github.io/BASPLib/}{BASPLib code library}.

\subsection{Narrow field of view}
\label{sec:impl_narrow}
Under the narrow-field-of-view approximation, the classical measurement operator $\bsmat\Phi$ reduces to the NUFFT of Section~\ref{sec:classical_imaging}, implemented with \texttt{FINUFFT} for CPU and \texttt{cuFINUFFT} for GPU. Both use the ``exponential of semicircle'' interpolation kernel \citep{barnett2019parallel} rather than the Kaiser--Bessel kernel of \citet{fessler2003nonuniform}, with a tolerance of $10^{-3}$ and an upsampling factor of 1.25, corresponding to a $5\times5$ kernel, \ie $J = 25$.
As the images in our validation are monochromatic, the visibilities of all channels and snapshots are handled by a single NUFFT evaluated at all $D$ $uv$ points. As these points are fixed, the NUFFT is set up once, sorting the points and preparing the FFTs, and this setup is reused at every application of $\bsmat \Phi$ and its adjoint.

For the RAPHA compression operator $\bsmat R$, flagged visibilities, as well as physical autocorrelations, are set to zero when assembling the covariance matrices $\bsmat C_{kb}$ from the visibilities, so that they do not contribute to the compressed measurements. As in \citet{leblanc2025mrop}, $\bsmat\Phi$ and $\bsmat R$ are applied successively rather than with the on-the-fly accumulation assumed in Section~\ref{sec:complexity}, since the data considered fit in GPU memory. $\bsmat R$ is thus applied to all channels and snapshots at once rather than in a loop. The beamforming vectors, generated from a fixed random seed, are stored as a single tensor of size $KB\times\bar Q\times Q$ rather than regenerated, trading memory for speed: the virtual covariance matrices $\bar{\bsmat C}_{kb}$ are obtained for all $(k,b)$ with two batched matrix products, after which the RMAs in frequency and time reduce to two dense matrix products.

A single GPU will be used for the simulations of Section~\ref{sec:sim}. When several GPUs are used, as will be the case for the VLA observations of 3C\,273 in Section~\ref{sec:real_data_3c273}, the frequency channels are dealt out to the GPUs in turn. For the classical measurement operator $\bsmat\Phi$, the image is copied to all GPUs, each of which applies its own NUFFT to compute the visibilities at the $uv$ coverage of its allocated channels.\footnote{Alternatively, the FFT of the zero-padded image could be computed once and the resulting oversampled grid communicated to all GPUs, each degridding it locally at the $uv$ points of its own channels. This would trade the FFT repeated on every GPU, of cost $\mathcal O(2N\log_2 N)$, which is small compared to the degridding of the $D$ visibilities when $D \gg N$, for the communication of the grid at each application of $\bsmat\Phi$ and its adjoint. This is not possible here, as \texttt{FINUFFT} and \texttt{cuFINUFFT} do not separate the FFT from the degridding.} For the adjoint, the images back-projected by all GPUs are summed.
For $\bsmat R$ with RAPHA, each GPU applies the projection onto the virtual array, the RMAs in frequency over its own channels, and the RMAs in time. By linearity, summing the resulting partial compressed vectors across GPUs yields the compressed vector, which is shared with all GPUs at little cost, its size $\bar D$ being of the order of $N$.
For the adjoint, each GPU applies these steps in reverse order, from the compressed vector to the visibilities of its own channels, which it back-projects with a single adjoint NUFFT. The back-projected images of all GPUs are then summed.

\subsection{Wide field of view with $w$-stacking}
\label{sec:impl_wstack}
For wide fields of view, the $w$-term is modelled by $w$-stacking \citep{offringa2014wsclean}. The visibilities are partitioned into $N_w$ stacks by $k$-means clustering of their $w$-coordinates. For each stack $j$, the full image is multiplied pixelwise by the $w$-term evaluated at the centroid $w_j$ of the stack, via a diagonal operator $\bsmat W_j$, before a NUFFT degrids it at the $uv$ points of that stack only, so that $\bsmat\Phi = (\bsmat G_j\bsmat F\bsmat Z\bsmat W_j)_{j=1}^{N_w}$, with $\bsmat G_j$ the degridding matrix of stack $j$. Conversely, the adjoint back-projects the visibilities of each stack with the adjoint NUFFT, multiplies the result by the conjugate of this $w$-term, and sums over the stacks. As each visibility belongs to a single stack, the degridding cost is unchanged, but $\bsmat\Phi$ now requires $N_w$ NUFFTs per application instead of one, so that the computations on the oversampled grid are repeated for each of the $N_w$ modulated images.

When the computation requires distribution across multiple GPUs, distributing the channels as in Section~\ref{sec:impl_narrow} would require every GPU to apply the NUFFTs of all $N_w$ stacks. The stacks are therefore distributed across the GPUs instead, so that the NUFFT of each stack is applied on a single GPU. The stacks are assigned to balance the load, each to the GPU with the smallest total cost so far, the cost of a stack being its number of visibilities plus a fixed cost, independent of that number, for its NUFFT and $w$-term modulation. As in the narrow-field case, the image is copied to all GPUs when applying $\bsmat\Phi$, and the images back-projected by all GPUs are summed when applying its adjoint.

With RAPHA, $\bsmat R$ is still applied on each GPU to the visibilities of its own channels. As each covariance matrix $\bsmat C_{kb}$ gathers the baselines of a channel and snapshot from several stacks, which may be held by different GPUs, the visibilities delivered by $\bsmat\Phi$ are first exchanged between GPUs to be regrouped by channel, an all-to-all communication of the size $D$ of the uncompressed data, and conversely before the adjoint of $\bsmat\Phi$ is applied. This regrouping is not required by the classical measurement operator, whose residuals can be computed stack by stack, and is thus an overhead specific to the RAPHA compression operator.

\section{Validation in simulation}
\label{sec:sim}

\begin{deluxetable*}{llccccc}
\tablecaption{Compression rate, reconstruction quality and time per iteration of uSARA and R2D2 from uncompressed, BDA-compressed and RAPHA-compressed data, over 200 inverse problems with images of size $N = 512\times512$, each run on a single NVIDIA A100-80\,GB GPU. The R2D2 series applied to BDA-compressed data is the one trained on uncompressed data. RAPHA compresses the data to the image size, $\bar D/N = 1$, whereas the data-to-image-size ratios of uncompressed and BDA-compressed data are given as ranges over the inverse problems. The compression rate is averaged over the inverse problems, and the SNR, logSNR and relative time per iteration are given as mean $\pm$ standard deviation. The relative time per iteration is the ratio of the time per iteration to that from uncompressed data with the same algorithm, computed for each inverse problem.\label{tab:sim_results}}
\tablehead{
\colhead{Algorithm} & \colhead{\begin{tabular}{@{}c@{}}Compression\end{tabular}} & \colhead{\begin{tabular}{@{}c@{}}Compression rate,\\ $D/\bar{D}$ (mean)\end{tabular}} &
\colhead{\begin{tabular}{@{}c@{}}Data-to-image-size\\ratio, $\bar D/N$\end{tabular}} & \colhead{SNR (dB)} & \colhead{logSNR (dB)} & \colhead{\begin{tabular}{@{}c@{}}Relative time\\per iteration \end{tabular}}
}
\startdata
\multirow{3}{*}{uSARA} & None  & --   & $[1.50, 700]$ & $27.4 \pm 4.0$ & $19.4 \pm 4.6$ & 1 \\
 & BDA   & 8.41 & $[0.40, 78.2]$ & $27.4 \pm 3.9$ & $19.3 \pm 4.6$ & $0.82 \pm 0.18$ \\
 & RAPHA & 80.9 & 1.00          & $27.4 \pm 3.5$ & $19.4 \pm 2.9$ & $1.29 \pm 0.17$ \\
\hline
\multirow{3}{*}{R2D2}  & None  & --   & $[1.50, 700]$ & $30.5 \pm 3.6$ & $21.9 \pm 3.6$ & 1 \\
  & BDA & 8.41 & $[0.40, 78.2]$ & $30.5 \pm 4.0$ & $21.9 \pm 3.7$ & $0.97 \pm 0.13$ \\
  & RAPHA & 80.9 & 1.00          & $30.4 \pm 2.8$ & $21.9 \pm 3.9$ & $1.09 \pm 0.13$ \\
\enddata
\end{deluxetable*}

\begin{figure*}
    \centering
    \includegraphics[width=0.9\linewidth]{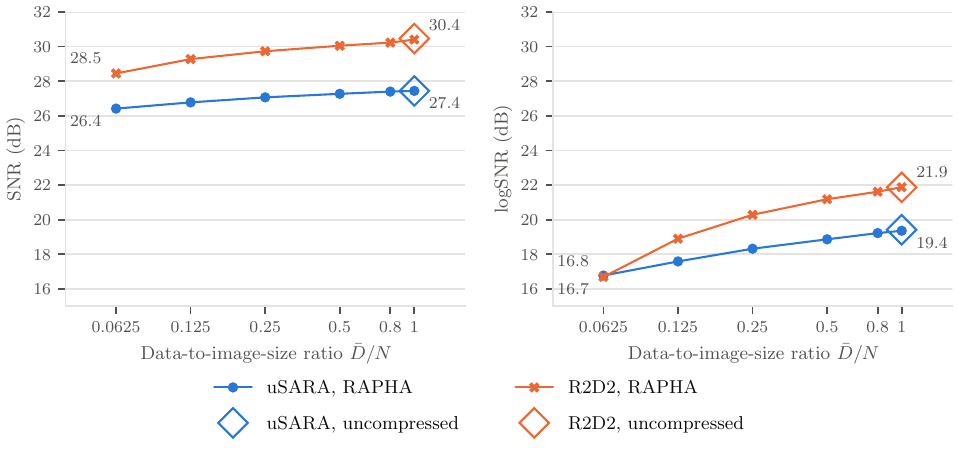}
    \caption{Average SNR (left) and logSNR (right) of the reconstructions from RAPHA-compressed data against the data-to-image-size ratio $\bar D/N$ (in log scale), with uSARA (blue) and R2D2 (orange), over the inverse problems of Table~\ref{tab:sim_results}. The diamonds give the averages obtained from uncompressed data, whose data-to-image-size ratios span $D/N \in [1.50, 700]$, placed at $\bar D/N = 1$ for comparison. The values at the end points of the curves are given next to them.}
    \label{fig:snrs}
\end{figure*}

This section validates RAPHA in simulation for monochromatic image formation from multi-frequency-channel VLA observations. Reconstructions from RAPHA-compressed data are compared with those from uncompressed data and BDA-compressed data, with both uSARA and R2D2. All experiments test RAPHA compression at a data size equal to or below the image size. 
\subsection{Experimental setup}
\label{sec:sim_setup}
Our simulations follow the validation setup of \citet{aghabiglou2025toward}, extended to multi-frequency-channel data. As ground-truth images, we consider the same dataset as in our previous works \citep{aghabiglou2025toward,leblanc2025mrop}. These images are of size $N = 512 \times 512$ pixels and normalised to a peak intensity of 1, with dynamic ranges in $[10^3, 5~10^5]$. 
A total of 200 inverse problems are generated using VLA antenna configurations A and C with varying observation settings, with $Q = 27$ antennas, $K \in \{1, 2, 4, 8, 16, 32, 64\}$ frequency channels, and $B \in [698, 11168]$ snapshots. The data of each inverse problem are simulated with random observation parameters. In particular, the visibilities are weighted with Briggs weighting, with a robustness parameter drawn uniformly at random in $[-1, 1]$ for each inverse problem, in contrast to the fixed uniform weighting considered in \citet{leblanc2025mrop}. The data are simulated under the narrow-field-of-view approximation, so that the $w$-term is neglected, and in the absence of DIEs and DDEs, so that the measurement operator $\bsmat\Phi$ reduces to the NUFFT of Section~\ref{sec:classical_imaging}.

The uncompressed data, labelled `None' in Table~\ref{tab:sim_results}, correspond to data-to-image-size ratios $D/N \in [1.50, 700]$. The data compressed by RAPHA correspond to $\bar D/N \in \{1/16, 1/8, 1/4, 1/2, 0.8, 1\}$, the number of virtual antennas $\bar Q$ and the numbers of RMAs in frequency $\bar K$ and in time $\bar B$ being set for each inverse problem so as to reach a user-defined target $\bar D$, with similar reductions in antennas, frequency and time, \ie $Q/\bar Q \simeq K/\bar K \simeq B/\bar B$. RAPHA is applied to the simulated visibilities through visibility-based acquisition, which yields the same measurements as antenna-based acquisition, as shown in Section~\ref{sec:rapha_model}.
As a benchmark, BDA is applied by averaging the visibilities in both time and frequency, over intervals that grow as the baseline length decreases \citep{wijnholds18,Atemkeng2018}, with each averaged visibility modelled in $\bsmat\Phi$ at its average $uv$ point and its weight accounting for the number of averaged samples.

Image formation is performed with uSARA and R2D2, described in Section~\ref{sec:algos}.
Two R2D2 series were trained, one for uncompressed data and one for RAPHA-compressed data, the latter with $\bar D/N$ drawn at random in $[0.5, 1.25]$. Both training sets share the same 20\,000 ground-truth images, each paired with a VLA $uv$ coverage simulated as for the inverse problems above, the RAPHA training data being obtained by applying RAPHA to these same simulated visibilities.
BDA-compressed data yield normalised dirty images comparable to those from uncompressed data, so they are imaged with uSARA and with the R2D2 series trained on uncompressed data, without retraining. As Section~\ref{sec:sim_results} will show, BDA-compressed data yield a reconstruction quality on par with uncompressed and RAPHA-compressed data with both algorithms, so that BDA serves here as a benchmark for the compression rate.

\subsection{Evaluation metrics}
\label{sec:sim_metrics}
Reconstruction quality is assessed quantitatively via the signal-to-noise ratio (SNR) in dB, defined as 
\begin{equation}
    {\rm SNR}(\hat{\bs x}, \bs x^\star) = 20 \log_{10} ( \norm{\bs x^\star}{2} / \norm{\bs x^\star - \hat{\bs x}}{2} ),
    \label{eq:snr}
\end{equation}
where $\hat{\bs x}$ is the reconstructed image and $\bs x^\star$ is the ground truth. Given the high dynamic ranges of interest, the reconstructed images are shown in logarithmic scale, using the mapping
\begin{equation}
    \rlog : \bs x \mapsto \frac{\max(\bs x)}{\log_{10}(d)} \log_{10} \bigg( \frac{d }{\max(\bs x)} \bs x + 1 \bigg),
\end{equation}
where $d$ is the dynamic range of the image $\bs x$.
The logSNR computes the SNR of the images mapped to logarithmic scale as 
\begin{equation} \label{eq:logsnr}
    \text{logSNR}(\hat{\bs x}, \bs x^\star) = \text{SNR}(\rlog(\hat{\bs x}), \rlog(\bs x^\star)).
\end{equation}

For qualitative assessment, we also display the \emph{relative error} map $\bs\epsilon_x$, which shows where the reconstruction departs from the ground truth relative to the local intensity, thereby highlighting errors in faint emission. It is computed only where the ground-truth intensity $x^\star_j$ at pixel $j$ reaches the assumed noise level $1/d$, the ratio being dominated by noise below it, and is set to 0 elsewhere, \ie
\begin{equation} \label{eq:rel_diff}
    (\bs \epsilon_{x})_j := \left\lbrace \begin{array}{cc}
        |\hat{x}_j - x^\star_j| / x^\star_j, & \text{if}~x^\star_j \geq 1/d  \\
        0, & \text{otherwise.} 
    \end{array} 
    \right.
\end{equation}

Compression is quantified via the compression rate (uncompressed-to-compressed data size ratio) $D/\bar D$ and the data-to-image-size ratio $\bar D/N$, both defined in Section~\ref{sec:rapha_model}.

\subsection{Results}
\label{sec:sim_results}
\begin{figure*}
    \centering
    \includegraphics[width=0.97\linewidth]{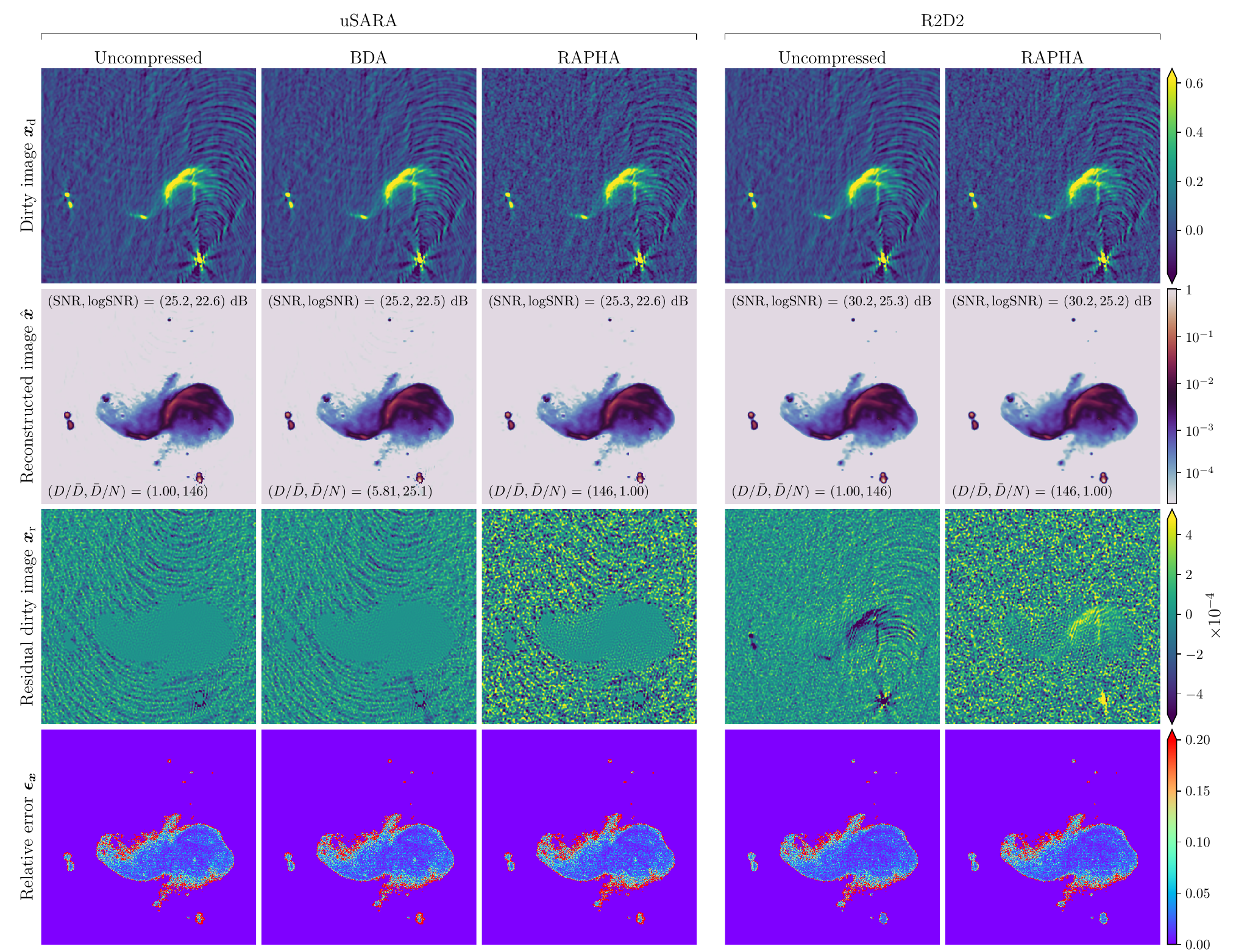}
    \caption{Reconstructions with uSARA (columns 1--3) and R2D2 (columns 4--6) of the galaxy Messier 106 ($N = 512\times512$, $d=3.70~10^4$) from a simulated VLA observation, from uncompressed, BDA-compressed (5.81-fold) and RAPHA-compressed (146-fold) data, RAPHA projecting $(Q, K, B) = (27, 64, 1701)$ onto $(\bar Q, \bar K, \bar B) = (8, 19, 493)$. From top to bottom: normalised dirty image $\kappa\bs x_{\rm d}$, reconstructed image $\hat{\bs x}$ in logarithmic scale, normalised residual dirty image $\kappa\bs x_{\rm r}$, and relative error map $\bs\epsilon_{x}$, displayed on $[0, 0.2]$, values above 0.2 being saturated. Dirty and residual dirty images are computed with the measurement operator of the reconstruction. Labels give (SNR, logSNR) and $(D/\bar D, \bar D/N)$, with $\bar D = D$ for uncompressed data.}
    \label{fig:sim_P23Hetdex20}
\end{figure*}

\paragraph{Compression to the image size.}
At the image size, $\bar D/N = 1$, RAPHA compresses the data by a factor of 80.9 on average, nearly ten times that of BDA, which provides an average factor of 8.41. Table~\ref{tab:sim_results} compares RAPHA's reconstruction quality with that from uncompressed and BDA-compressed data. For both algorithms, RAPHA preserves the reconstruction quality obtained from uncompressed data: the average SNR and logSNR obtained from RAPHA-compressed data are within 0.1\,dB of those, with R2D2 providing improvements of 3\,dB and 2.5\,dB over uSARA in SNR and logSNR, respectively. RAPHA thus serves optimisation and deep-learning algorithms alike, as expected from its algorithm-agnostic imaging model of Section~\ref{sec:rapha_data_model}. BDA also preserves the reconstruction quality obtained from uncompressed data, for both uSARA and R2D2, but at a much lower compression rate. Compared to imaging from uncompressed data, RAPHA increases the time per iteration by about 30\% and 10\% for uSARA and R2D2, respectively, due to the RAPHA compression operator $\bsmat{R}$ involved in the measurement operator when computing the residual dirty image. 

\paragraph{Compression below the image size.}
Figure~\ref{fig:snrs} reports the average SNR and logSNR of RAPHA as $\bar D/N$ decreases from 1 to $1/16$, which multiplies the compression rate by up to 16, to about 1300 on average. Meanwhile, the time per iteration decreases only slightly, as the gridding and degridding of the uncompressed visibilities, the FFT and the proximal step of uSARA or the DNN inference of R2D2, which dominate the imaging costs, do not depend on $\bar D$. For both algorithms, the quality decreases gradually from that obtained from uncompressed data. The SNR decreases by 1.0\,dB for uSARA and about 2\,dB for R2D2. The logSNR, which is used to assess the imaging precision of the faint emission, is more sensitive to the compression, decreasing by 2.6\,dB and 5.2\,dB for uSARA and R2D2, respectively. R2D2 nevertheless remains above uSARA in SNR, the two being on par in logSNR at $\bar D/N = 1/16$. At $\bar D/N = 1/8$, R2D2 is still as good as uSARA at the image size, with a higher SNR ($29.3$ against $27.4$\,dB) and a comparable logSNR ($18.9$ against $19.4$\,dB). The steeper decrease of R2D2 in logSNR is expected, as its RAPHA training set, described in Section~\ref{sec:sim_setup}, only covers $\bar D/N \in [0.5, 1.25]$. It may be reduced by training over a wider range of $\bar D/N$.

\paragraph{Visual inspection.}
Figure~\ref{fig:sim_P23Hetdex20} displays the reconstructions from uncompressed, BDA-compressed and RAPHA-compressed data for a representative inverse problem, simulated from the image of the galaxy Messier 106, at compression rates of 5.81 for BDA and 146 for RAPHA.
For both uSARA and R2D2, the reconstructed images from RAPHA-compressed data are visually highly comparable to those from uncompressed and BDA-compressed data, which is in agreement with the numerical results. 
The normalised dirty images from uncompressed and BDA-compressed data are nearly identical, consistent with imaging BDA-compressed data with the R2D2 series trained on uncompressed data, whereas that from RAPHA-compressed data displays a noise-like background, which motivates the dedicated R2D2 series for RAPHA-compressed data.
The normalised residual dirty images show how well the reconstructed images fit their respective data. Over the extended emission, those of the three uSARA reconstructions are all noise-like, showing that the reconstruction from RAPHA-compressed data fits this emission as well as those from uncompressed and BDA-compressed data. All three normalised R2D2 residual dirty images retain faint structures on the bright lobe and compact sources. As these also appear from uncompressed data, they are likely not caused by the compression, and are consistent with the normalised R2D2 residual dirty images reported by \citet{aghabiglou2025toward}.
The relative error maps show the same spatial distribution of errors across all reconstructions: the errors are low within the extended emission and largest on its faint edges and around the compact sources, where $x^\star_j$ approaches the threshold $1/d$. The errors from RAPHA-compressed data are comparable to those from uncompressed and BDA-compressed data. R2D2 shows smaller errors than uSARA around the compact sources. These results illustrate that RAPHA preserves the reconstruction quality obtained from uncompressed data at a 146-fold compression.

\begin{figure*}
    \centering
    \includegraphics[width=0.97\linewidth]{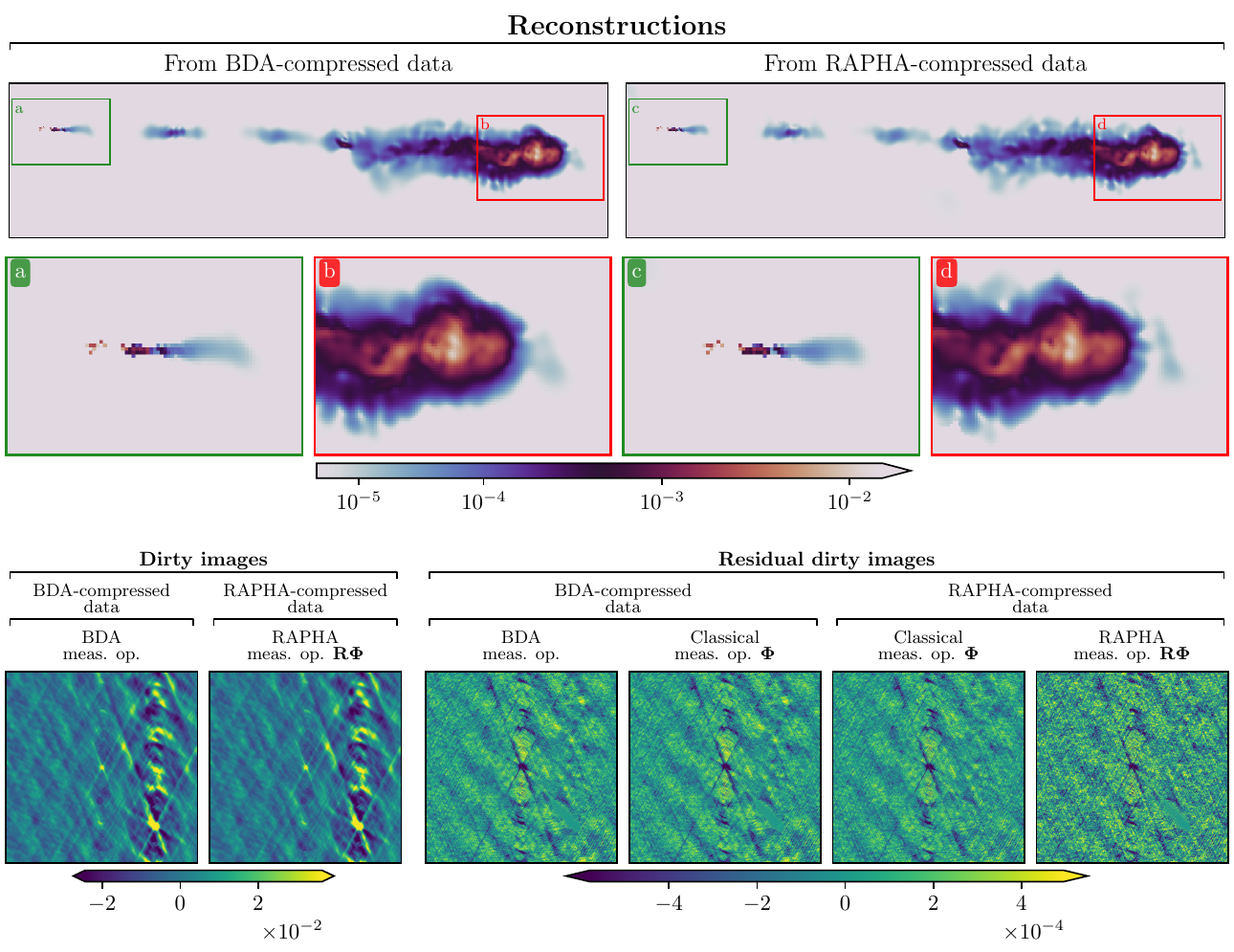}
    \caption{Reconstructions with uSARA of the quasar 3C\,273 from VLA X-band observations, for an image of size $N = 1024\times1024$ with a pixel size of 0.0634\,arcsec and a field of view of $0.018\arcdeg\times0.018\arcdeg$, from BDA-compressed data, with $D_{\rm bda}/N = 21.0$, a 3.29-fold compression, and from RAPHA-compressed data, with $\bar D/N = 1.00$, a 69.2-fold compression, the uncompressed data corresponding to $D/N = 69.2$. RAPHA projects the physical array $(Q, K, B) = (27, 64, 3421)$ onto the virtual array $(\bar Q, \bar K, \bar B) = (9, 22, 1324)$, \ie reductions by $(3.0, 2.9, 2.6)$ in antennas, frequency and time.
    Top: reconstructed images in logarithmic scale, from BDA-compressed (left) and RAPHA-compressed (right) data, shown as a strip along the jet rotated by $45\arcdeg$, with zooms on the nucleus (a, c) and on the end of the jet (b, d). Intensities above $1.5~10^{-2}$ are saturated.
    Bottom: normalised dirty images, \ie divided by the peak of the corresponding PSF (left), labelled by the data they are computed from, and normalised residual dirty images (right), labelled by the data their reconstruction is formed from, BDA- or RAPHA-compressed, each also labelled by the measurement operator applied, that of BDA, $\bsmat\Phi$ or $\bsmat R\bsmat\Phi$. The normalised residual dirty images computed with $\bsmat\Phi$ are recomputed from the uncompressed data, so that both reconstructions are compared on the same footing.}
    \label{fig:3c273}
\end{figure*}
\section{Validation on real observations}
\label{sec:real_data}
This section studies the performance of RAPHA on real data acquired with the VLA and MeerKAT, in comparison with imaging from uncompressed and BDA-compressed data, using the image formation algorithm uSARA. The reconstructions from uncompressed data, also formed, are almost identical to those from BDA-compressed data, with normalised residual dirty images of the same standard deviation, as Table~\ref{tab:real_data} will show. The figures therefore display the reconstructions from BDA- and RAPHA-compressed data only, the uncompressed data serving as the reference for data fidelity and computational cost. R2D2 series have so far been demonstrated at small scale and for the VLA, and are therefore not considered in our real data validation. For real data, $D$ counts the unflagged visibilities only.

\subsection{VLA observations of 3C\,273}
\label{sec:real_data_3c273}

\begin{deluxetable*}{llcccccc}[t]
\tabletypesize{\small}
\tablecaption{Data-to-image-size ratio, compression rate, data fidelity and computational cost of uSARA from uncompressed, BDA-compressed and RAPHA-compressed data, for the VLA observations of 3C\,273 and the MeerKAT observations of ESO\,137-006. The standard deviation of the normalised residual dirty image is computed with the classical measurement operator $\bsmat\Phi$ for all reconstructions. Iterations are the cumulative number of Forward--Backward iterations over the 20 reweightings, the time per iteration is given as mean $\pm$ standard deviation, and the imaging time is the total wall-clock time of these iterations, on four NVIDIA A100-80\,GB GPUs.\label{tab:real_data}}
\tablehead{
\colhead{Observation} & \colhead{Compression} & \colhead{\begin{tabular}{@{}c@{}}Data-to-image-\\size ratio, $\bar D/N$\end{tabular}} & \colhead{\begin{tabular}{@{}c@{}}Compression\\rate, $D/\bar D$\end{tabular}} & \colhead{\begin{tabular}{@{}c@{}}Normalised residual\\dirty image std\end{tabular}} & \colhead{Iterations} & \colhead{\begin{tabular}{@{}c@{}}Time per\\iteration (ms)\end{tabular}} & \colhead{\begin{tabular}{@{}c@{}}Imaging\\time (min)\end{tabular}}
}
\startdata
\multirow{3}{*}{3C\,273 (VLA)} & None & 69.2 & -- & $1.85~10^{-4}$ & 26\,836 & $16.9 \pm 2.6$ & 8.0 \\
 & BDA & 21.0 & 3.29 & $1.85~10^{-4}$ & 26\,978 & $7.8 \pm 1.0$ & 3.7 \\
 & RAPHA & 1.00 & 69.2 & $1.78~10^{-4}$ & 25\,755 & $25.8 \pm 1.1$ & 11.3 \\
\hline
\multirow{3}{*}{\begin{tabular}{@{}l@{}}ESO\,137-006\\(MeerKAT)\end{tabular}} & None & 31.7 & -- & $3.34~10^{-5}$ & 6\,639 & $135 \pm 11$ & 15.6 \\
 & BDA & 5.33 & 5.95 & $3.34~10^{-5}$ & 6\,920 & $79 \pm 12$ & 10.0 \\
 & RAPHA & 1.00 & 31.7 & $4.28~10^{-5}$ & 6\,127 & $254 \pm 15$ & 27.0 \\
\enddata
\end{deluxetable*}

\subsubsection{Data description}
\label{sec:real_data_desc}
The data correspond to VLA observations of the radio-loud quasar 3C\,273 in the X band, acquired with $Q = 27$ antennas in configuration A, with a single pointing centred at the inner core of 3C\,273, at right ascension $12^{\rm h}29^{\rm m}06\fs700$ (J2000) and declination $+02\arcdeg03\arcmin08\farcs60$ \citep{leblanc2025mrop}. The observations, conducted over 6 days, total approximately 10.44\,hr, corresponding to $B=3421$ snapshots. The data are carefully calibrated for DIEs using well-established techniques in \texttt{AIPS}, consisting of iterative self-calibration alternating between DIE calibration steps and Cotton--Schwab \texttt{CLEAN} imaging steps \citep{schwab1983global}. 
Unlike the proof of concept of \citet{leblanc2025mrop}, which considered a single channel at 8.872\,GHz, we retain all $K = 64$ frequency channels and $B = 3421$ snapshots. We consider the formation of an image of size $N = 1024 \times 1024$, with a pixel size of about 0.0634\,arcsec and a corresponding field of view of $0.018\arcdeg \times 0.018\arcdeg$ and a super-resolution factor of 1.86, from naturally-weighted data, and the uncompressed data correspond to a data-to-image-size ratio of $D/N = 69.2$. Given the small field of view, we adopt the narrow-field-of-view approximation, neglecting the $w$-term. The DIE solutions are applied to the data, and residual DDEs are neglected, so that $\bsmat\Phi$ reduces to the NUFFT of Section~\ref{sec:classical_imaging}, and the $K=64$ channels are distributed across four GPUs as described in Section~\ref{sec:impl_narrow}.
RAPHA reduces each dimension by about a factor of three. The $Q = 27$ physical VLA antennas become $\bar Q = 9$ virtual antennas, and the $K = 64$ channels and $B = 3421$ snapshots are combined into $\bar K = 22$ and $\bar B = 1324$ RMAs. This brings the data-to-image-size ratio to $\bar D/N = 1$, a 69.2-fold compression. As a benchmark, BDA is applied as described in Section~\ref{sec:sim_setup}, bringing the data-to-image-size ratio to $D_{\rm bda}/N = 21.0$, a 3.29-fold compression.

\subsubsection{Results}
\label{sec:real_data_results}
Figure~\ref{fig:3c273} displays the uSARA reconstructions of 3C\,273 from BDA- and RAPHA-compressed data, at compression rates of 3.29 and 69.2, respectively. As the emission is confined to the jet, which extends from the nucleus at the image centre towards its lower right corner, the reconstructions are shown as a strip along the jet, rotated by $45\arcdeg$, with zooms on the nucleus and on the end of the jet.
The two reconstructions are visually consistent, with a peak intensity of 0.064 in both. Each recovers the jet over about four orders of magnitude in intensity. Both show the same compact knots and faint jet extension near the nucleus (zooms a and c), and nearly identical hotspot and filamentary emission at the end of the jet (zooms b and d). The two reconstructions differ mainly in the morphology of the faintest emission around the jet, at intensities below $10^{-4}$.

The normalised dirty image from RAPHA-compressed data closely matches that from BDA-compressed data at the displayed intensity range. Both reconstructions achieve high data fidelity, as evidenced by their normalised residual dirty images. To compare them on the same footing, the normalised residual dirty images of both reconstructions are also computed from the uncompressed data, \ie with the classical measurement operator $\bsmat\Phi$ in place of that of BDA or of the RAPHA one $\bsmat R\bsmat\Phi$ in the expression of $\kappa\bs x_{\rm r}$ given in Section~\ref{sec:algos}. The two normalised residual dirty images are then nearly identical, and both exhibit the same structures along the jet and around the nucleus, which may be attributed to residual calibration errors, the data being calibrated for DIEs only. Their standard deviations, reported in Table~\ref{tab:real_data}, are $1.85~10^{-4}$ for BDA, equal to that of the reconstruction from uncompressed data, and $1.78~10^{-4}$ for RAPHA, \ie 4\% lower. The normalised residual dirty image of BDA computed with its own measurement operator closely resembles that computed with $\bsmat\Phi$, whereas that of RAPHA computed with the RAPHA measurement operator, in the compressed data domain, displays additional noise-like fluctuations.
As shown in Table~\ref{tab:real_data}, the time per iteration of uSARA is 7.8\,ms for BDA, about half that from uncompressed data, owing to the smaller data size, and 25.8\,ms for RAPHA, about 1.5 times that from uncompressed data. With numbers of iterations within 5\% of one another, the imaging time amounts to 3.7, 8.0 and 11.3\,min from BDA-compressed, uncompressed and RAPHA-compressed data, respectively. The ratio of 1.5 between RAPHA and uncompressed data remains well below the upper bound of about 4.4 given by the cost expressions of Section~\ref{sec:complexity}. RAPHA thus reaches a compression rate 21 times that of BDA, with a reconstruction quality and a data fidelity on par with it.

\subsection{MeerKAT observations of ESO\,137-006}
\label{sec:real_data_meerkat}
\begin{figure*}
    \centering
    \includegraphics[width=0.96\linewidth]{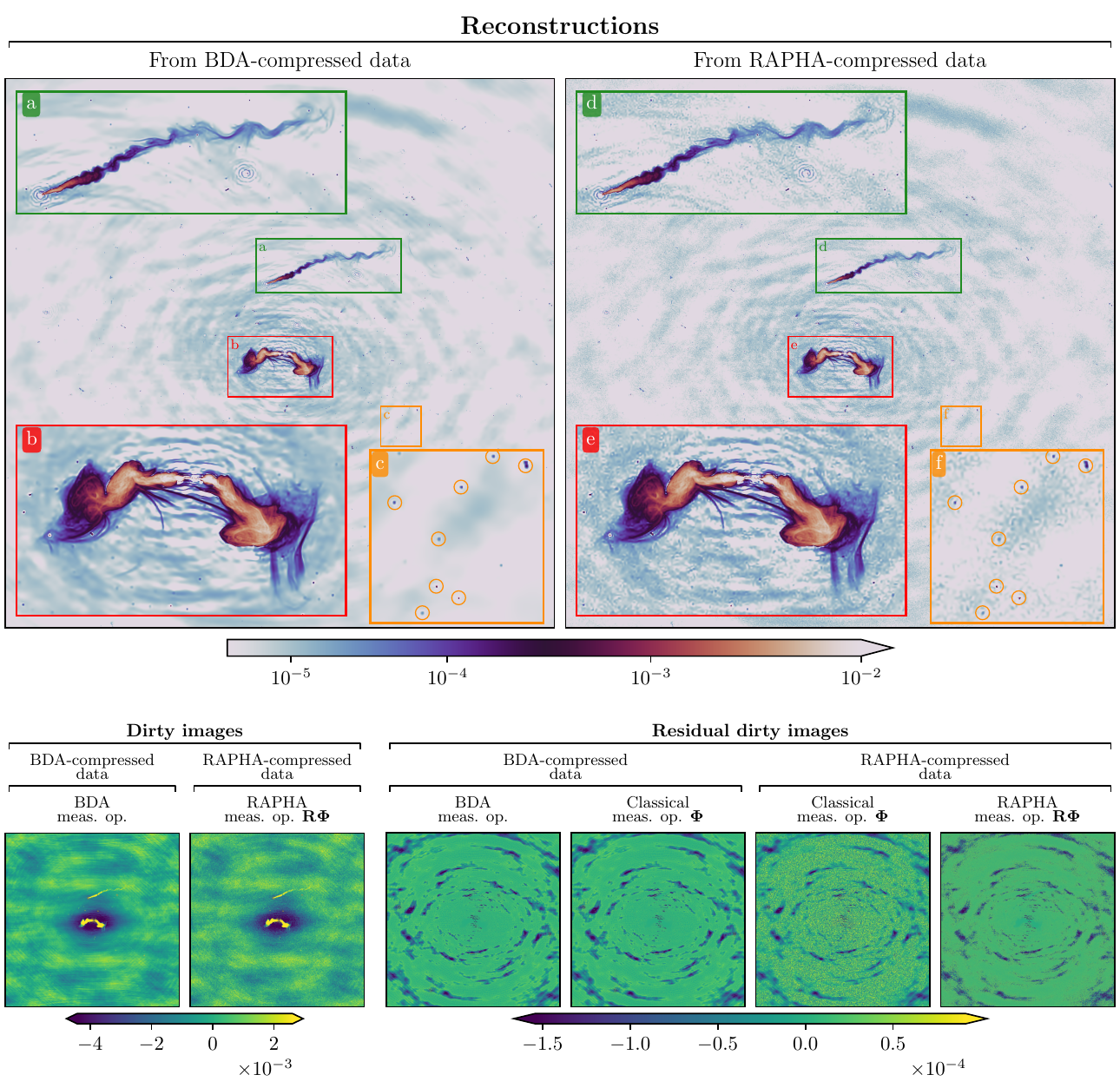}
    \caption{Reconstructions with uSARA of the field containing the radio galaxy ESO\,137-006 from MeerKAT L-band observations in the low band (961--1145\,MHz), for an image of size $N = 4096\times4096$ with a pixel size of 1.68\,arcsec and a field of view of $1.91\arcdeg\times1.91\arcdeg$, from BDA-compressed data, with $D_{\rm bda}/N = 5.33$, a 5.95-fold compression, and from RAPHA-compressed data, with $\bar D/N = 1.00$, a 31.7-fold compression, the uncompressed data corresponding to $D/N = 31.7$. RAPHA projects the physical array $(Q, K, B) = (64, 220, 3149)$ onto the virtual array $(\bar Q, \bar K, \bar B) = (21, 76, 1051)$, \ie reductions by $(3.0, 2.9, 3.0)$ in antennas, frequency and time.
    Top: reconstructed images in logarithmic scale, from BDA-compressed (left) and RAPHA-compressed (right) data, with three zooms inset in each: on the neighbouring radio galaxy ESO\,137-007 (a, d), on ESO\,137-006 (b, e), and on a $300\times300$-pixel region of the field containing faint compact sources (c, f), where circles mark the eight compact sources recovered at the same pixel positions in both reconstructions. Intensities above $10^{-2}$ are saturated.
    Bottom: normalised dirty images, \ie divided by the peak of the corresponding PSF (left), labelled by the data they are computed from, and normalised residual dirty images (right), labelled by the data their reconstruction is formed from, BDA- or RAPHA-compressed, each also labelled by the measurement operator applied, that of BDA, $\bsmat\Phi$ or $\bsmat R\bsmat\Phi$. The normalised residual dirty images computed with $\bsmat\Phi$ are recomputed from the uncompressed data, so that both reconstructions are compared on the same footing.}
    \label{fig:meerkat}
\end{figure*}

\subsubsection{Data description}
\label{sec:real_data_meerkat_desc}
The data correspond to MeerKAT L-band observations of a wide field of view containing the radio galaxy ESO\,137-006, the brightest radio galaxy in the Norma cluster, previously imaged with CLEAN \citep{ramatsoku2020collimated}, and with uSARA and the plug-and-play algorithm AIRI \citep{dabbech2022first}. MeerKAT \citep{asad21meerkat} comprises $Q = 64$ antennas, with baselines of up to 8\,km. Previous analysis of these observations by \citet{ramatsoku2020collimated} revealed multiple collimated synchrotron threads connecting the lobes of the radio galaxy.
The observations and their calibration are detailed by \citet{ramatsoku2020collimated}. The data are averaged down to 1024 channels of 0.84\,MHz, about 7\,hr of on-target time being used, and self-calibrated for phase with WSClean \citep{offringa2014wsclean} and CubiCal \citep{kenyon2018cubical}, with no further calibration.
We consider the ``low''-band subset of the data \citep{dabbech2022first}, spanning 961--1145\,MHz and centred at 1053\,MHz, \ie $K = 220$ frequency channels, with $B = 3149$ snapshots.
We consider the formation of an image of size $N = 4096 \times 4096$, with a pixel size of 1.68\,arcsec, corresponding to a field of view of $1.91\arcdeg\times1.91\arcdeg$ and a super-resolution factor of about 2, from Briggs-weighted data with robustness parameter 0. The uncompressed data correspond to a data-to-image-size ratio of $D/N = 31.7$. 
RAPHA reduces each dimension by about a factor of three, as in the 3C\,273 case. The $Q = 64$ physical MeerKAT antennas become $\bar Q = 21$ virtual antennas, and the $K = 220$ channels and $B = 3149$ snapshots are combined into $\bar K = 76$ and $\bar B = 1051$ RMAs. This brings the data-to-image-size ratio to $\bar D/N = 1$, a 31.7-fold compression, against $D_{\rm bda}/N = 5.33$, a 5.95-fold compression, for BDA.

As the narrow-field-of-view approximation does not hold for this wide field, we account for the $w$-term in the measurement operator via $w$-stacking with $N_w = 40$ stacks, distributed across four GPUs as described in Section~\ref{sec:impl_wstack}.

\subsubsection{Results}
\label{sec:real_data_meerkat_results}
Figure~\ref{fig:meerkat} displays the uSARA reconstructions of the field of ESO\,137-006 from BDA- and RAPHA-compressed data, at compression rates of 5.95 and 31.7, respectively.
The two reconstructions are visually consistent, with a peak intensity of 0.062 in both. The radio galaxy ESO\,137-006 (zooms b and e) is recovered with the collimated synchrotron threads connecting its lobes, and the neighbouring radio galaxy ESO\,137-007, north of ESO\,137-006 (zooms a and d), with the filamentary detail of its jet. Both reconstructions also display an extended ringing structure around ESO\,137-006 and across the field, which may be attributed to residual calibration errors.

The two reconstructions differ in the texture of their faintest background. The RAPHA reconstruction displays a noise-like background, granular at the pixel scale, across the field, at intensities of the order of $10^{-5}$, \ie about four orders of magnitude below the peak, whereas the background of the BDA reconstruction is smooth and diffuse at similar intensities. This background also affects the faint extended emission around ESO\,137-006 (zoom e). It does not, however, prevent the recovery of faint compact sources: the eight found in the BDA reconstruction in zoom (c), with peak intensities down to about $3~10^{-5}$, appear at the same pixel positions in the RAPHA reconstruction (zoom f).

In assessing data fidelity, the normalised residual dirty images of both reconstructions, computed with the classical measurement operator, are dominated by the same ringing structure. Their standard deviations, reported in Table~\ref{tab:real_data}, are $3.34~10^{-5}$ for BDA, equal to that of the reconstruction from uncompressed data, and $4.28~10^{-5}$ for RAPHA, \ie 28\% higher, showing that the RAPHA reconstruction fits the uncompressed data nearly as well, its higher value being consistent with the noise-like background of its reconstruction. Computed with the measurement operator of each reconstruction, the normalised residual dirty images retain this ringing structure.
As shown in Table~\ref{tab:real_data}, the time per iteration of uSARA is 79\,ms for BDA, about 0.6 times that from uncompressed data, and 254\,ms for RAPHA, about 1.9 times that from uncompressed data, partly owing to the exchange of visibilities between GPUs as described in Section~\ref{sec:impl_wstack}. This brings the imaging time to 10.0, 15.6 and 27.0\,min from BDA-compressed, uncompressed and RAPHA-compressed data, respectively, RAPHA converging in 8\% fewer iterations than from uncompressed data. The ratio of 1.9 remains well below the upper bound of about 11 given by the cost expressions of Section~\ref{sec:complexity} for $\bar V = 210$, showing that this bound is loose in practice.
RAPHA thus reaches a compression rate 5.3 times that of BDA, with a reconstruction quality on par with it apart from the faintest background.

\section{Conclusions}
\label{sec:conclusion}

In this work, we extended the MROP technique for RI data compression to multi-frequency-channel data and introduced the RAPHA concept, whereby the physical array is projected onto a virtual array with fewer antennas, longer time averaging, and wider frequency averaging.

In VLA simulations, RAPHA compressed the data to the image size by a factor of 80.9 on average, nearly ten times that of BDA, without loss of reconstruction quality for both uSARA and R2D2, at an increase in time per iteration of about 30\% and 10\%, respectively. The quality decreased only gradually further below the image size.

On real observations, the uSARA reconstructions from RAPHA-compressed data at the image size were consistent with those from BDA-compressed data, both in the narrow field of view of the VLA observations of 3C\,273, at a compression rate of 69.2 against 3.29 for BDA, and in the wide field of view of the MeerKAT observations of ESO\,137-006, modelled with $w$-stacking, at a compression rate of 31.7 against BDA's 5.95. Their normalised residual dirty images, computed from the uncompressed data, had standard deviations comparable to those of BDA. As RAPHA compresses the data to the image size, its compression rate equals the data-to-image-size ratio of the uncompressed data, which reaches up to 1000 for the SKA.

Future work includes demonstrating RAPHA within joint calibration and imaging, which its explicit forward model enables, and implementing its antenna-based acquisition in software correlators, with compatible flagging strategies, for integration into telescope pipelines. RAPHA will also be extended to wideband and polarisation imaging, and tested on real data with a large-scale version of R2D2 currently in development.

\begin{acknowledgments} 
The authors would like to thank R.~A.~Perley for providing VLA observations of 3C\,273.
The research of CC and YW was supported by UK Research and Innovation under the STFC grants ST/W000970/1 and UKRI1186, and \href{https://breakthroughinitiatives.org/initiative/1}{the Breakthrough Listen Initiative}.
The research of LJ and OL was supported by the FRS-FNRS (QuadSense, T.0160.24) and the ``Fonds dédié aux actions de recherche concertée'' (ARC) (Grant ``25-30-150-GRAVIT-AI'').
This work used the DiRAC Extreme Scaling service Tursa at the University of Edinburgh, managed by the EPCC on behalf of the STFC DiRAC HPC Facility (www.dirac.ac.uk) at the University of Edinburgh (grant APP51638). The DiRAC service at Edinburgh was funded by BEIS, UKRI and STFC capital funding and STFC operations grants. DiRAC is part of the UKRI Digital Research Infrastructure. The authors acknowledge the use of resources provided by the Isambard-AI National AI Research Resource (AIRR) \citep{mcintosh2024isambard}. Isambard-AI is operated by the University of Bristol and is funded by the UK Government’s Department for Business, Innovation, Science and Trade (DBIST) via UK Research and Innovation; and the Science and Technology Facilities Council [ST/AIRR/I-A-I/1023].
The National Radio Astronomy Observatory is a facility of the National Science Foundation operated under cooperative agreement by Associated Universities, Inc.

\end{acknowledgments}

 \software{\texttt{PyTorch} \citep{paszke2019pytorch}, \texttt{FINUFFT} \citep{barnett2019parallel}, \texttt{cuFINUFFT} \citep{shih2021cufinufft}}
\facility{\href{https://public.nrao.edu/telescopes/vla/}{VLA}, \href{https://www.sarao.ac.za/meerkat/}{MeerKAT}}

\section*{Data Availability}
RAPHA codes are available in the \href{https://basp-group.github.io/BASPLib/}{BASPLib code library}, where uSARA and R2D2 codes are also available. BASPLib is developed and maintained by the Biomedical and Astronomical Signal Processing Laboratory (\href{https://basp.site.hw.ac.uk/}{BASP}). 

Images used to generate training, validation, and testing datasets are sourced as follows. 
Optical astronomy images are gathered from NOIRLab/NSF/AURA/H.~Schweiker/WIYN/T.~A.~Rector (University of Alaska Anchorage). 
Medical images are obtained from the NYU fastMRI Initiative database \citep{zbontar2018fastmri,knoll2020fastmri}. 
Radio astronomy images are obtained from the NRAO Archives, LOFAR HBA Virgo cluster survey~\citep{edler2023}, and LoTSS-DR2 survey~\citep{shimwell2022}. 
Observations of 3C\,273 were provided by R.~A.~Perley (NRAO). The self-calibrated data can be shared upon request to R.~A.~Perley (NRAO). Observations of ESO\,137-006 are available from the MeerKAT Archive (\url{https://archive.sarao.ac.za/}) under Project ID SCI-20190418-SM-01.
\bibliography{biblio}{}
\bibliographystyle{aasjournalv7}

\end{document}